\documentclass[11pt]{article}
\usepackage[letterpaper,margin=1.05in]{geometry}
\usepackage[T1]{fontenc}
\usepackage{lmodern,graphicx,xcolor,placeins,algorithm}
\usepackage[round,authoryear]{natbib}
\usepackage{xurl}
\usepackage{microtype,graphicx,booktabs}
\usepackage{amsmath,amssymb,amsthm,mathtools}
\usepackage{enumitem,placeins,tikz}

\usepackage[noend]{algpseudocode}

\usetikzlibrary{arrows.meta,plotmarks,positioning,calc,decorations.pathreplacing}
\numberwithin{equation}{section}
\newtheorem{theorem}{Theorem}[section]
\newtheorem{lemma}[theorem]{Lemma}
\newtheorem{proposition}[theorem]{Proposition}
\newtheorem{corollary}[theorem]{Corollary}

\theoremstyle{definition}

\theoremstyle{remark}

\newcommand{\E}{\mathbb E}

\newcommand{\ALG}{\operatorname{ALG}}
\newcommand{\OPT}{\operatorname{OPT}}

\definecolor{PaperInk}{HTML}{243449}
\definecolor{PaperTeal}{HTML}{21776F}
\definecolor{PaperBlue}{HTML}{315B88}
\definecolor{PaperAmber}{HTML}{A46422}
\definecolor{figblue}{RGB}{37,92,130}
\definecolor{figorange}{RGB}{178,91,36}
\definecolor{figgreen}{RGB}{45,111,86}

\usepackage[hyperfootnotes=false,colorlinks=true,linkcolor=blue!48!black,citecolor=teal!70!black,urlcolor=blue!55!black]{hyperref}
\allowdisplaybreaks[2]
\title{Online Facility Location and Multi-Root\\Aggregation with Maximum Delay}
\author{
Tianhang Lu\thanks{The first two authors contribute equally.},
Runtian Ren,
Shengcai Liu\\[4pt]
\small Guangdong Provincial Key Laboratory of Brain-Inspired Intelligent Computation,\\
\small Department of Computer Science and Engineering,\\
\small Southern University of Science and Technology, Shenzhen 518055, China\\
\small liusc3@sustech.edu.cn
}
\date{}

\newcommand{\hull}{\operatorname{hull}}
\newcommand{\dist}{\operatorname{dist}}
\newcommand{\spn}{\operatorname{span}}
\newcommand{\tree}{\mathcal T}

\hypersetup{pdftitle={Online Facility Location and Multi-Root Aggregation with Maximum Delay},pdfauthor={Tianhang Lu, Runtian Ren, Shengcai Liu}}

\tikzset{fld/.style={font=\small,text=PaperInk,line cap=round,line join=round},
         guide/.style={densely dashed,draw=PaperInk!28},
         point/.style={circle,fill=PaperTeal,inner sep=2.2pt},
         svc/.style={rectangle,draw=PaperBlue,fill=white,inner sep=2.5pt,line width=1pt}}
\begin{document}
\maketitle
\begin{abstract}
A service chooses one of $k$ fixed sites, connects a batch of pending requests, and pays for the site, the connections and the longest wait in the batch. Each service expires immediately. We compare two ways of charging for connections on finite metrics. With individual distances we obtain strict competitive ratios of $33.5$ deterministically and $100/3$ in expectation for arbitrary nonnegative opening fees. With shared edges each batch buys a Steiner tree to one root and pays its own waiting charge. On trees the optimal ratios grow as $\Theta(\log k)$ deterministically and $\Theta(\log\log k)$ with randomization against an oblivious adversary. Both lower bounds hold even for free leaf roots.

On general metrics we give a deterministic ratio of $k+2$ and a randomized ratio of $O(\log k\log\log k)$ as $k$ grows, independent of the number of possible request locations. We build a random tree using only the roots as centers. An online construction assigns submodular prices to requests mapped to the same vertex. After projection, merging intersecting offline batches lets us bound the loss from these prices by a constant on intervals of the local arrival order. The online policy can still serve arbitrary subsets. For graphs with a bounded number of edges outside a spanning tree, both tree orders remain tight.
\end{abstract}

\section{Introduction}

Serving two groups together saves a waiting charge and may save an opening fee. It can also force some clients to travel farther. Whether the savings justify that extra distance depends on how we charge for paths the clients share.

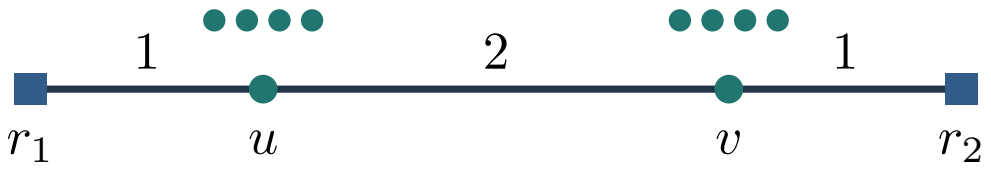
\begin{figure}[ht]
\centering
\begin{tikzpicture}[x=1.54cm,y=.70cm,font=\small]
\draw[line width=1.35pt,PaperInk] (0,0) -- (4,0);
\foreach \x/\txt in {0/r_1,4/r_2}{
 \fill[PaperBlue] (\x-.07,-.15) rectangle (\x+.07,.15);
 \node[below=4pt] at (\x,0) {$\txt$};}
\foreach \x/\txt in {1/u,3/v}{
 \fill[PaperTeal] (\x,0) circle (2.7pt);
 \node[below=4pt] at (\x,0) {$\txt$};
 \foreach \i in {-.21,-.07,.07,.21}{\fill[PaperTeal] (\x+\i,.65) circle (2.1pt);}}
\foreach \x/\lab in {.5/1,2/2,3.5/1}{\node[above] at (\x,0) {$\lab$};}
\end{tikzpicture}
\caption{The blue squares are free sites. A single batch rooted at $r_1$ pays once for the longest wait. All eight paths use the leftmost edge. Individual connections charge for it eight times, shared connections once.}
\label{fig:path}
\end{figure}

Consider the path in Figure~\ref{fig:path}. Four clients appear at each of $u$ and $v$ at time zero. A service chooses one of the two endpoints and pays the cost of reaching its clients plus the longest wait among them. Suppose that we have already waited three time units. Should we still serve each side locally?

If each client pays its distance to the chosen site, local service costs $8+2\cdot3=14$, and a single service costs $16+3=19$. If we pay once for each edge used in a batch, the comparison reverses. Local service costs $2+2\cdot3=8$, and a single service costs $3+3=6$. In the second case, waiting has made it worthwhile to cross the middle edge. An online algorithm must decide whether to wait before seeing the next clients. At the time of the first arrivals it could still serve the two sides separately for just two units of edge cost.

We study both rules with a nonnegative fee for each use of a site. A facility closes immediately after service. The first rule gives facility location with maximum delay on a metric. The second gives multi-root multilevel aggregation with maximum delay on a tree and a rooted Steiner forest problem on a general metric. In the latter problem each batch buys a Steiner tree connecting its requests to one root. Different batches may use the same edge and pay for it separately. The site used by a batch is its root. Each root is fixed, so choosing it has no effect on the positions available to the next batch.

A batch pays for the time from its earliest arrival until service. For example, a dispatcher may keep a separate job open for each outbound transmission and charge for how long each job remains outstanding. Two jobs that finish together still occupy two such intervals. The cost would change if the dispatcher charged just once for the union of these intervals.

\subsection{Our Contributions}

Facility location and multi-root tree aggregation have been studied under independent Poisson arrivals \citep{stochastic}. We ask for guarantees on every finite input, allowing the requests in different branches to be correlated. Table~\ref{tab:results} compares the two rules. The offline column gives polynomial-time approximation factors. The online columns give strict guarantees, with expectation taken on each fixed input. For shared edges on trees we determine the optimal dependence on $k$. Write $L=1+\log k$ and $J=1+\log L$ in the table.
\begin{table}[ht]
\centering
\caption{Competitive guarantees with arbitrary nonnegative fees per use. The first and third rows give upper bounds. Both tree lower bounds hold with free roots and carry over to general metrics.}
\label{tab:results}
\vspace{4pt}
\small
\begin{tabular}{@{}lccc@{}}
\toprule
Connection rule & Offline & Deterministic & Randomized\\
\midrule
Individual distances on metrics & $3$ & $33.5$ & $100/3$\\
Shared edges on trees & $2$ & $\Theta(L)$ & $\Theta(J)$\\
Shared edges on metrics & $O(L)$ in expectation & $k+2$ & $O(LJ)$\\
\bottomrule
\end{tabular}
\end{table}

The distinction already appears on trees with free sites. With individual connections it is optimal to serve each request immediately at a nearest site. With shared edges the competitive ratio grows with the number of sites.

\begin{theorem}\label{thm:main}
Over trees with $k$ roots, the optimal competitive ratios are
\[
 \Theta(1+\log k) \quad\text{deterministically},\qquad
 \Theta(1+\log(1+\log k))\quad\text{with randomization}.
\]
The randomized bound is against an oblivious adversary. More precisely, the randomized ratio is at least $\ln\ln k-\ln 6-o(1)$ as $k$ grows. Both upper bounds are strict, with polynomial bit complexity on rational inputs. The lower bounds hold for zero activation costs, leaf roots and integral edge lengths and dates, even with an additive constant fixed for each tree.
\end{theorem}

On general metrics the dependence on the number of possible client locations can be removed entirely. Section~\ref{sec:metrics} gives a deterministic ratio of $k+2$ and a randomized ratio of $O(LJ)$. When a bounded number of edge deletions suffices to obtain a tree, a partition into regions with exact tree distances recovers both optimal tree orders.

Charging an edge up to any fixed finite number of times per batch preserves both lower bounds, whereas a positive lower bound on the cost of each additional crossing suffices for a constant ratio (Section~\ref{sec:tariffs}). Appendix~\ref{sec:predictions} asks what happens if a predictor recommends the site and closing time of each group. Under exact optimality on perfect advice, the worst-case ratio can remain constant for individual connections and must grow linearly in $k$ for shared trees.

The role of the waiting charge can be isolated on trees. With additive delay, a deterministic assignment fixed before arrivals increases the spatial cost of \emph{every} rooted batch by at most $92/9$ when the batch is split by assigned root (Theorem~\ref{thm:rootprojection}). Each request keeps its wait. Thus the optimal deterministic and randomized ratios with up to $k$ free roots are each within this factor of their respective one-root ratios at the same vertex budget (Corollary~\ref{cor:additive}). With maximum delay the split can repeat the entire waiting charge.

\subsection{Our Techniques}

\paragraph{Why one root is different.}
A single rooted subtree cost is subadditive, so waiting until its cost equals the age of the oldest request gives a factor of two \citep{cover,single}. Taking the cheapest root can destroy subadditivity. Put one request at each of two free sites at positive distance. Each singleton costs zero and a joint service costs the distance between sites. If one waiting charge covered a whole forest, we could serve both requests at their own sites for zero spatial cost.

\paragraph{Irrevocable assignments from a changing cover.}
For a connected support $S$, let $d(v)$ denote distance to the nearest free root. Attaching $S$ to a root costs $w(S)+\min_{v\in S}d(v)$, including the support itself. Replacing the minimum by a maximum loses at most a factor of two. It lets intersecting supports merge without losing a certificate of optimality. We pay this factor once for the entire recursion.

At a separator, discount by $j/D$ the entire cost of a service crossing the separator, including its waiting charge. Write $F_j$ for the optimum modified cover value on the stream entering the region. A request is routed centrally or locally when it arrives. The central queue costs at most $D(F_j-F_{j-1})$ offline. The child cover values sum to at most $F_j$, even if the final cover has absorbed all earlier local services. We prove this by saving a tight witness at each insertion. When $j$ is sampled with probabilities nearly doubling at consecutive indices, the average of $2F_j-F_{j-1}$ is at most $(1+2^{1-D})F_D$. Taking $D$ of order $\log\log k$ keeps this loss bounded through $O(\log k)$ levels.

\paragraph{A connection with parking permits.}
For $K$ permit types the respective optimal orders are $K$ and $\log K$ \citep{permit,ct}. These orders agree with ours for $K=\Theta(\log k)$. Yet committing to a rooted subtree lease at arrival gives an unbounded ratio even with one root (Proposition~\ref{prop:lease}). The randomized lower bound of \citet{ct} iterates $x\mapsto x/(1-e^{-x})$. Starting at one, we recover its $h$th iterate to within $o(1)$ using a finite distribution on trees with $\ln k=\Theta(h\ln h)$. At ratio $x$, buying the whole tree caps the offline bill at roughly the cost of $mx$ local rounds. For a geometric horizon $N$ of mean $m$, the ratio $\E[\min\{N,\lceil mx\rceil\}]/m$ tends to $1-e^{-x}$ for fixed $x$. Section~\ref{sec:lb} controls the error as $x$ and the height grow.

Following the geometric stopping idea of \citet{permit}, we release trials for a random number of rounds. All branches share the same horizon, yet a policy may stop serving one branch locally and continue in every other branch. We charge an attachment edge or an actual waiting payment at the first such interruption. A simulation up to the next boundary keeps the child lower bound valid without revealing the stopping coin. For deterministic policies a uniform bound on the loss at every interrupted prefix permits constant branching. These arguments allow the policy to postpone choosing the root until the service itself.

\paragraph{Connecting points within a cluster.}
We use the $k$ roots as centers of a random tree to keep the distortion bound independent of the number of client locations. Several points can now share a tree address even when connecting them in the original metric is expensive. We assign a submodular cost to each subset of arrivals at an address. Two projected offline batches visiting the same address during overlapping time spans can merge. The resulting batches are contiguous in the local arrival order, so it suffices to bound the cost increase on intervals.

\paragraph{Individual connections.}
The metric algorithm limits the combined rate of price growth at each facility after clients can pay for their own connections. A packing program maximizes the total growth subject to these limits. Its prices pay for separated groups of clients, while nested time intervals allow nearby clients to share an opening. Only the calendar uses randomness, with eleven fair bits for the entire input. For the joint batch at $r_1$ in Figure~\ref{fig:path}, this accounting charges the leftmost edge eight times.

\section{A common price bound for choosing a site}\label{sec:common}

Let $F$ denote a known nonempty set of $k$ sites. The metric or tree, the sites and their fees are known in advance. Request $i$ reveals a location $x_i$ at its arrival time $a_i\ge0$. On a tree, sites and requests are vertices. Labels follow the order of revelation, with a fixed order within ties, and carry no advance information. Distinct occurrences retain distinct labels, even at coincident points and dates. At time $t$ a service chooses a site $f$ and a nonempty batch $A$ of pending requests. It pays
\[
 h_f(A)+t-\min_{i\in A}a_i
\]
and clears exactly $A$. The spatial payment $h_f(A)$ includes a fee $c_f\ge0$. With individual connections in a finite metric $(X,d)$ and with shared connections in a finite weighted tree $\tree$, respectively, we use
\[
 h_f^{\rm ind}(A)=c_f+\sum_{i\in A}d(x_i,f),\qquad
 h_f^{\rm sh}(A)=c_f+w\bigl(\hull(\{f\}\cup\{x_i:i\in A\})\bigr).
\]
The hull is the minimal connected subtree and $w$ sums its edge lengths. Tree lengths are nonnegative. On a tree the individual payment counts an edge once for each path to $f$ using it, and the shared payment counts it once if any such path uses it. Set $h_f(\varnothing)=0$ throughout. Both functions are monotone and submodular. Indeed the fee and each shared edge are weighted indicators that a set of occurrences is hit, while individual distances are additive.

For shared connections on a general finite metric let $\operatorname{ST}_X(U)$ denote the minimum total length of a connected network spanning $U$ with Steiner points in $X$. The spatial cost for a nonempty batch is
\[
 h_f^{\rm net}(A)=c_f+\operatorname{ST}_X(\{f\}\cup\{x_i:i\in A\}).
\]
This gives the tree formula on the full vertex metric of a tree. Several simultaneous batches form a collection of separately charged rooted trees. In particular, paths in two different batches are paid twice wherever they coincide. For a fixed site this cost is subadditive by union.

The system starts empty. All arrivals at a date precede actions there. Every service expires immediately and pays separately, even at simultaneous openings. Every finite input must be completed without its length or an end signal. For a fixed input let $\OPT$ denote the minimum cost with full information. A strict ratio $r$ means $\ALG\le r\OPT$ on every input, with $\E[\ALG]$ on the left for randomization against an oblivious adversary. For the algorithms in our main results, running time is polynomial in the bit length of the known instance and the revealed rational prefix. Randomized algorithms must complete each finite input almost surely.

\subsection{A certificate on every arrival}

Write $\spn(A)=\max_{i\in A}a_i-\min_{i\in A}a_i$. Serving a batch at its last arrival minimizes its delay. Thus the offline problem partitions the requests into batches and chooses a site for each. Any nonnegative prices satisfying
\begin{equation}\label{eq:joint}
 y(A):=\sum_{i\in A}y_i\le h_f(A)+\spn(A)
 \qquad(f\in F,\ A\ne\varnothing)
\end{equation}
sum to at most $\OPT$. Equivalently, a cover by batches suffices since assigning each occurrence once can only decrease cost.

For individual connections write $(x)_+=\max\{x,0\}$. In any fixed closed interval $I$ the most demanding subset contains all clients with positive surplus over their distance. Hence \eqref{eq:joint} is equivalent to
\begin{equation}\label{dual:compact-window}
 \sum_{i:a_i\in I}(y_i-d(x_i,f))_+\le c_f+|I|\qquad(f\in F).
\end{equation}
For shared paths it is equivalent to
\begin{equation}\label{eq:treewindow}
 \sum_{i:x_i\in S,\ a_i\in I}y_i\le c_f+w(S)+|I|
 \qquad(S\text{ a connected subtree containing }f).
\end{equation}
In each direction one either takes the arrival span and minimal support of a batch or uses monotonicity to enlarge its window and support. Endpoints at arrival dates suffice.

\subsection{Executing one queue}

For a fixed label $b$, let $p_b$ denote a normalized, monotone, nonnegative and subadditive spatial price and let $K_b$ denote the offline optimum on its assigned stream. When the queue at $b$ first becomes nonempty at time $u$, wait until $t-u=p_b(P_t)$, where $P_t$ denotes its pending requests. Recompute after all arrivals at a date and serve the entire queue at equality. The deadline can only move later before service. This rule completes every finite input, including zero-price batches.

\begin{lemma}\label{lem:timer}
The total cost on a fixed queue is at most $2K_b$ on its assigned stream.
\end{lemma}
\begin{proof}
Each online service costs at most twice the length of its waiting interval $I=[u,t)$. These intervals are disjoint. In an offline solution let $V$ denote the union of the half-open intervals from the earliest assigned arrival to each service. If $y\in I\setminus V$, every request pending online at $y$ has already been served offline by $y$. All these services occur in $I$. By monotonicity and subadditivity of $p_b$, their spatial payments sum to at least $p_b(P_y)>y-u$. Hence the total offline spatial cost paid in $I$ bounds $|I\setminus V|$, by taking the supremum of the uncovered times when there are any. The remaining length is $|I\cap V|$. Summing over intervals bounds their total length by the offline cost.
\end{proof}

\subsection{What one set of prices can pay for}

\begin{proposition}\label{prop:joint}
For $k$ normalized, monotone, nonnegative submodular spatial costs on occurrences, a common price vector gives a strict deterministic ratio of $2k$. The costs of a fixed set are determined when its members arrive. The algorithm uses oracles for cost evaluation and for finding a batch of minimum residual cost containing the new request at each site.
\end{proposition}
\begin{proof}
Process ties in a fixed order. Insert $i$ at the largest price preserving \eqref{eq:joint}, namely
\[
 y_i=\min_{f,A\ni i}\bigl(h_f(A)+\spn(A)-y(A\setminus\{i\})\bigr)
\]
over the revealed labels. Route $i$ to the minimizing site, saving the tight batch as a witness. The price is nonnegative by monotonicity, also for a singleton. Future labels at zero price preserve all constraints by restriction. Tight witnesses stay tight.

For a common site, two witnesses sharing an occurrence have intersecting arrival intervals. Their spans sum to at least the spans of their union and intersection. Together with submodularity and feasibility this gives
\begin{align*}
 y(A)+y(B)&=y(A\cup B)+y(A\cap B)\\
 &\le h_f(A\cup B)+\spn(A\cup B)+h_f(A\cap B)+\spn(A\cap B)\\
 &\le y(A)+y(B).
\end{align*}
Merge intersecting witnesses at this site until disjoint. They still cover every occurrence routed here, although they can also contain occurrences routed elsewhere. Their total cost is at most the sum of all prices. Restricting to the assigned stream and applying Lemma~\ref{lem:timer} proves the claim after summing over sites.
\end{proof}

For individual connections the minimum can be found by scanning left endpoints and all positive surpluses in each window, forcing the new request into the batch. For trees one finds a connected support of maximum prize minus length containing the site and the new request, as detailed in Section~\ref{sec:implementation}. With two sites this already gives ratio four. With many sites a price may pay for a witness at each of them. We next examine what has to be fixed at arrival and what can be decided later.

\subsection{What a permit can commit to}\label{sec:leases}

In the parking permit problem, a permit covers future driving days within its validity interval. The number $K$ of permit types governs the optimal competitive ratios, of orders $K$ and $\log K$ \citep{permit,ct}. Could the $O(\log k)$ levels of a spatial decomposition serve as permit types?

On a tree with free roots, a lease specifies a connected subtree $S$ containing a root and a finite closed interval $I$, at cost $w(S)+|I|$. An online policy buys immutable leases. Each arrival must be assigned immediately to a purchased lease containing its location and date, possibly bought upon this arrival. Leases are paid separately. Offline a batch gives a lease on its hull and arrival span. Conversely, at the right endpoint of each lease one can serve all its assigned requests, after processing arrivals there. This direction works online as well. Hence the two offline optima coincide, and a competitive bound for buying leases would transfer to batching.

\begin{proposition}\label{prop:lease}
For every integer $n\ge2$ there is a one-root tree on which even randomized online lease purchases have ratio at least $n/3$ against an oblivious adversary. This holds even with a fixed additive term on that tree. Batching on this tree has a deterministic ratio of two.
\end{proposition}
\begin{proof}
Join the root to a hub by a unit edge and attach $n^2$ leaves to the hub by edges of length $1/n$. In a block of length one, release $n$ requests at distinct fixed dates, each at a leaf sampled independently and uniformly from the $n^2$ outer leaves. Offline, one lease for the block and the paths to its requested leaves costs at most three.

Repeat for $Q$ independent blocks separated by gaps of length at least $n$. Immediately before revealing request $i$, let $p_i$ denote the fraction of outer leaves covered at its date by leases already bought. Conditional on this history, its hit probability is $p_i$. Each miss forces a distinct new payment of the unit edge. Write $V$ for total spending on leaf edges and interval lengths. We claim that $\sum_i p_i\le V$ on every realization.

Indeed, a lease reaching $b$ outer leaves contributes at most $nb/n^2=b/n$ to the sum in the first block it meets, paid by its leaf edges. If it meets $a$ additional blocks, they contribute at most $an$, paid by its interval length since it crosses at least $a$ gaps. Summing over leases proves the claim, allowing overlaps. Thus
\[
 \E[\text{lease cost}]\ge Qn-\E\left[\sum_i p_i\right]+\E[V]\ge Qn .
\]
The offline cost is at most $3Q$ on every input. Averaging and letting $Q$ grow proves the lower bound. Lemma~\ref{lem:timer} gives the batching guarantee.
\end{proof}

A lease fixes the entire subtree at arrival. Our algorithm assigns each arrival to a queue and chooses the subtree when the queue is served.

\section{Shared connections on a tree}\label{sec:covers}

On a tree, the cost of adding a client depends on which edges the other clients in the batch use. Each inequality in \eqref{eq:treewindow} specifies a connected support and a root. We now allow a support to choose its own root and modify the spatial charge so that intersecting tight supports can merge. This lets us preserve an optimal cover as requests arrive.

Represent any fee $c_f$ by moving the root to a new leaf at distance $c_f$ from $f$, leaving request locations unchanged. Every service at that leaf uses the added edge and every original service can be extended by it. Let $R$ denote the resulting free roots and $\tree$ the full augmented tree.

\subsection{A spatial cost that allows merging}

Let $d(v)=\min_{r\in R}\dist(v,r)$, computed in the full augmented tree even when working inside a smaller connected region. For a nonempty connected vertex subtree $S$, set
\[
 g(S)=w(S)+\max_{v\in S}d(v).
\]
The exact price of connecting $S$ to a root is $w(S)+\min_{v\in S}d(v)$. Since $d$ is 1-Lipschitz, its range on $S$ is at most $w(S)$. In particular $g$ is within a factor of two of that exact price.

The minimum-distance expression itself can fail the inequality needed to merge overlapping subtrees. On a unit path $r_1,x,r_2$ with roots at its ends, the two single edges cost one each. Their union costs two and their intersection $\{x\}$ costs one, giving a total of three. With the maximum-distance expression, the two edges cost two each and the union and intersection cost three and one.

A cylinder $C=S\times[u,v]$ covers all occurrences in this set and has cost $c(C)=g(S)+v-u$. For a connected region $P$, let $F(P,X)$ denote the minimum total cylinder cost covering a finite set $X$ of labeled occurrences in $P$, with spatial supports contained in $P$. Use $F(P,\varnothing)=0$. Assigning each occurrence to one covering cylinder and serving at its last assigned arrival gives a schedule. Conversely an offline service gives a cylinder on its purchased subtree and arrival span. Thus
\begin{equation}\label{eq:surrogate}
 \OPT(X)\le F(\tree,X)\le 2\OPT(X).
\end{equation}
The upper comparison is made only once, at the top of the recursion. At full price Lemma~\ref{lem:cover} below therefore gives a factor-two offline schedule on every prefix. The minimum cover value is nondecreasing since any cover of a longer prefix covers the shorter one.

\subsection{Discounting a separator}

Fix $z\in P$. At a parameter $\alpha\in[0,1]$ use the cost
\[
 c_\alpha(C)=
 \begin{cases}
 \alpha c(C)&z\in S,\\
 c(C)&z\notin S .
 \end{cases}
\]
Call the former cylinders central and the latter local. The discount applies to the entire cost, including the time span. These are prices for making decisions. Every actual service pays its full cost.

\begin{lemma}\label{lem:cover}
For a fixed parameter, a minimum cover of each prefix can be maintained so that its cylinders are disjoint and each old cylinder is contained in a new one. Nonnegative occurrence prices certify each of these optima.
\end{lemma}
\begin{proof}
For intersecting cylinders $C,D$, let $J$ denote the product of their spatial union and the hull of their intervals, and let $I=C\cap D$. The spatial intersection is connected. Edge lengths and interval lengths satisfy inclusion-exclusion. The maximum of $d$ on the intersection is at most the smaller of its two maxima. Hence
\begin{equation}\label{eq:uncross}
 c_\alpha(J)+c_\alpha(I)\le c_\alpha(C)+c_\alpha(D).
\end{equation}
Indeed the argument first proves the inequality at $\alpha=1$. If both cylinders are central, both $J$ and $I$ are central. If only $C$ is central, discounting increases the slack by $(1-\alpha)(c(J)-c(C))\ge0$. If neither is central, neither is their union.

Process occurrences in arrival order with a fixed order within ties. Write $Y(C)$ for the sum of prices already assigned to points of $C$. On insertion of $i$, give it the price
\begin{equation}\label{eq:price}
 y_i=\min_{C\ni(x_i,a_i)}\bigl(c_\alpha(C)-Y(C)\bigr).
\end{equation}
One can take the right endpoint to be $a_i$ and the left endpoint to be a revealed date. By induction all prices are nonnegative and $Y(C)\le c_\alpha(C)$ for every cylinder. A minimizing witness becomes tight, meaning equality holds. Tightness persists since future deposits are nonnegative and preserve feasibility.

Add that witness to the previous cover. For two intersecting tight cylinders, feasibility and \eqref{eq:uncross} imply
\[
 Y(C)+Y(D)\le Y(J)+Y(I)\le c_\alpha(J)+c_\alpha(I)\le Y(C)+Y(D).
\]
Replace them by $J$ and repeat until disjoint. Every resulting cylinder is tight, and the cover costs exactly the total price, a lower bound for any cover. Every replacement preserves containment of the previous cylinders. Zero prices and repeated occurrences cause no change to this argument.
\end{proof}

\subsection{Routing at one vertex}

Maintain the cover in Lemma~\ref{lem:cover}. Immediately after inserting a request, inspect its cylinder. If central, send the request to the service queue at $z$. Otherwise send it to the unique component of $P-\{z\}$ containing its site. The assignment never changes, even if later insertions absorb its witness into a central cylinder. The cover continues to include all occurrences received at $P$, including requests already served.

\paragraph{An assignment that survives a merge.}
Return to Figure~\ref{fig:path}, with just one arrival at $v$ at time zero and one at $u$ at time $1/4$. Take $z=u$ and $\alpha=2/5$. A singleton at $v$ costs one, while reaching $u$ costs $3\alpha=6/5$. The first request goes to the right component and deposits one. The second request can use a singleton for $2/5$ or a cylinder covering both requests for $(3+1/4)\alpha=13/10$. After subtracting the first deposit the second choice costs only $3/10$. This merges the first cylinder into a central one. The right component still has the first request and its original unit-price certificate.

A queue at $b$ has spatial cost on nonempty batches
\[
 p_b(U)=d(b)+w\bigl(\hull(\{b\}\cup\{x_i:i\in U\})\bigr).
\]
Use a root nearest to $b$ in the full tree and include its path to $b$. Sharing on this path can only reduce the actual cost. Write $K_b(X)$ for the offline optimum on this queue with spatial price $p_b$ and per-batch maximum wait.

Choose an integer $D\ge2$ and let $F_j$ denote the optimal cover value of the whole stream at this node for $\alpha=j/D$, $0\le j\le D$. Thus $F_0=0$ and $F_D=F(P,X)$. For a run at index $j\ge1$, let $Z$ denote its central assignments and $X_Q$ the assignments to child $Q$.

\begin{lemma}\label{lem:route}
For every input at the node and each $j\ge1$,
\begin{equation}\label{eq:route}
 \sum_Q F(Q,X_Q)\le F_j,\qquad
 K_z(Z)\le D(F_j-F_{j-1}).
\end{equation}
At $j=D$ we also have $K_z(Z)\le F_D$.
\end{lemma}
\begin{proof}
Save a copy of the disjoint-cover cylinder containing each local occurrence immediately after its insertion. Such a witness lies wholly in its child. No earlier central assignment is in it, since the earlier central cylinder is contained in a current central cylinder and the cover is disjoint. Every later occurrence in the saved witness receives price zero since the witness stays tight. Thus even after restricting the final price vector to occurrences sent to that child, the saved witness is tight at the undiscounted cost. Within each child merge the saved witnesses by \eqref{eq:uncross}. Every cylinder contained in the child is local in the parent. Thus the restricted prices are feasible for the entire child problem. The merged cover and this feasible price vector certify the exact identity
\begin{equation}\label{eq:childexact}
 F(Q,X_Q)=\sum_{i\in X_Q}y_i .
\end{equation}
Their sum over children is at most $F_j$. In the example, the final cover has no local cylinder at all. Charging the child only to final local cylinders would miss its entire cost.

Every occurrence assigned centrally still belongs to a central cylinder in the final cover. Let $U_j$ denote the total \emph{undiscounted} cost of its central cylinders. They serve these assignments at price at most $U_j$ since $d(z)\le\max_{v\in S}d(v)$ on each such support. Evaluating the same cover one grid step lower gives $F_{j-1}\le F_j-U_j/D$. At $j=D$ the central cylinders themselves cost at most the full value. This proves the claims for every tie choice.
\end{proof}

\subsection{Keeping track of roots outside a region}

Each region $P$ carries a set $B_P$ of representative vertices satisfying
\begin{equation}\label{eq:rep}
 d(x)=\min_{b\in B_P}\{\dist(x,b)+d(b)\}\qquad(x\in P).
\end{equation}
Initially take $B_{\tree}=R$. When $n=|B_P|>2$, choose $z$ so each component of $P-\{z\}$ contains at most $\lfloor n/2\rfloor$ representatives. Moving toward a component with more than half the representatives until none remains finds such a vertex. Each child $Q$ keeps its representatives and adds its unique neighbor of $z$ inside $Q$, counting duplicates only once. If a minimizing path in \eqref{eq:rep} leaves $Q$, it goes through this neighbor, which therefore gives equality as well. This handles regions containing no original root.

The number of representatives in a child is at most $\lfloor n/2\rfloor+1$, so the excess over two is at most half the previous excess. There are at most $s=\lceil\log_2 k\rceil$ splitting vertices on any recursion path.

\paragraph{Terminal regions.}
With at most two representatives, use the common prices of Proposition~\ref{prop:joint} for their queues. Here is the equivalent cylinder implementation. For each $b\in B_P$ allow all cylinders containing $b$ in their spatial part, at price $w(S)+d(b)+v-u$. Use a single price vector in \eqref{eq:price} with the minimum taken over all these choices of $b$ and cylinder. Send the insertion to one minimizing queue. For each fixed queue its witnesses are tight forever and merge whenever they intersect, since they share $b$ and the cost satisfies \eqref{eq:uncross} within that family. The disjoint merged cover costs at most the total of all prices, even if some prices were deposited by requests assigned elsewhere.

For every undiscounted cylinder on $S$ choose $x\in S$ and a representative attaining \eqref{eq:rep}. Adding the path from $x$ to $b$ gives an allowed cylinder with spatial cost at most $w(S)+d(x)\le g(S)$. Hence all deposits together cost at most $F(P,X)$. The sum of the queue optima at a terminal region is at most $2F(P,X)$.

\subsection{The two routing policies}

Construct the decomposition once. At each splitting vertex choose a discount once, independently of the input. Fix all choices among minimum witnesses and all merge orders deterministically from the local prefix, the local discount and the known tree. No queue outcome affects routing. The following steps process a new occurrence.
\begin{enumerate}
\item Start at the full tree. At each nonterminal region, deposit the price in \eqref{eq:price} in that region's own price vector. Merge its tight witness with all intersecting cover cylinders until no intersection remains.
\item If the merged cylinder contains the separator in its support, enqueue the occurrence at that separator and stop. Otherwise continue in the component containing the occurrence.
\item On reaching a terminal region, use its common prices to choose a representative and enqueue the occurrence there.
\end{enumerate}
A request contributes to the cover at each visited region but enters just one service queue. We first bound the sum of the offline optima of these queues.

\paragraph{Deterministic policy.}
Always use the undiscounted cover. By Lemma~\ref{lem:route}, all child values together are at most the input value and the central queue adds at most one more copy of that value. Induction from the terminal regions gives a sum of queue optima at most $(s+2)F(\tree,X)$.

\paragraph{Randomized policy.}
The second inequality of Lemma~\ref{lem:route} suggests randomizing the discount. At a single index, the difference $F_j-F_{j-1}$ can be large. To see how to choose the probabilities, suppose recursive calls cost at most $r$ times their input values, with $r\ge D$. Then children and separator together cost at most $r(2F_j-F_{j-1})$. In the average, the coefficient of an interior value $F_j$ vanishes if the next index is twice as likely. Placing the remaining mass at the first index makes the distribution dyadic and leaves a small residual term at that index.

Set $D=2+\lceil\log_2(s+1)\rceil$. At each splitting vertex draw a single independent index for its entire stream with probabilities
\begin{equation}\label{eq:grid}
 p_1=2/2^D,\qquad p_j=2^{j-1}/2^D\quad(2\le j\le D).
\end{equation}
Use the discount $j/D$ at that vertex. For example, at $D=3$ the probabilities of $1/3,2/3,1$ are $1/4,1/4,1/2$. The algorithm maintains only the selected cover. The neighboring cover values in the proof need not be computed.

\begin{lemma}\label{lem:rand}
For every fixed input the expected sum of queue optima is at most $e^{1/2}D F(\tree,X)$.
\end{lemma}
\begin{proof}
For a region with at most $\ell$ remaining splits along any path, use the induction coefficient $r_\ell=D(1+2^{1-D})^\ell$. The terminal bound is valid since $D\ge2$. Fix the full input and condition on the indices of the strict ancestors. This fixes the incoming stream for all $F_0,\ldots,F_D$. The current index still has law~\eqref{eq:grid}. Given its value $j$, the child streams are fixed since routing uses fixed tie orders and ignores service decisions. The descendant indices remain independent. With $r=r_{\ell-1}\ge D$, Lemma~\ref{lem:route} bounds the conditional expected sum by
\[
 rF_j+D(F_j-F_{j-1})\le r(2F_j-F_{j-1}).
\]
For this same incoming stream every cover has nondecreasing price in the index, hence so does its minimum. The inequality therefore uses $D\le r$ on a nonnegative difference. Averaging gives the cancellation
\[
 \sum_{j=1}^D p_j(2F_j-F_{j-1})
   =F_D+2^{1-D}F_1\le(1+2^{1-D})F_D ,
\]
since $F_0=0$, $2p_D=1$, $2p_1-p_2=2^{1-D}$ and $2p_j=p_{j+1}$ for $2\le j<D$. Thus the coefficient increases by a factor of at most $1+2^{1-D}$ at a split. Finally $s2^{1-D}\le1/2$, which proves the claim.
\end{proof}

\subsection{Implementation and competitive ratios}\label{sec:implementation}
Run the timer from Section~\ref{sec:common} on every final queue. At each date finish routing all tied arrivals before executing the timers. A queue's hull price is normalized at the empty set and subadditive since the hulls meet at the queue vertex. Combining the two policies with \eqref{eq:surrogate} and Lemma~\ref{lem:timer} gives strict ratios $4(s+2)$ and $4e^{1/2}D$, respectively.

\paragraph{Finding a minimum residual cylinder.}
For \eqref{eq:price} enumerate the left endpoint and a threshold $d_*$ among vertex distances. Keep only vertices with $d(v)\le d_*$. For a local witness remove $z$, and for a central witness require the path from $x_i$ to $z$. Skip thresholds deleting $x_i$ or a required path. Orient the remaining component of $x_i$ at that vertex. With node prizes equal to past prices in the window, maximize collected prize minus edge length times the applicable multiplier. At each vertex add the positive part of each child value minus its scaled edge cost, taking the full difference on required paths. Subtract the maximum from the scaled sum of $d_*$ and the interval length. Enumerating $d_*$ makes this exact, since any solution is considered at its actual maximum. Terminal queues use all vertices of the region, requiring the representative and adding its fixed toll. The tree and prefix sizes bound all loops polynomially. The price of each insertion is at most its singleton service cost via a representative attaining \eqref{eq:rep}. The price denominators divide $D$ times the product of input denominators, since each deposit subtracts earlier prices from one scaled cost. Each random index uses $D$ fair bits. The decomposition has at most one splitting node per vertex since removing a separator leaves disjoint children.

\section{Lower bounds from parallel branches}\label{sec:lb}

Both lower bounds use trees built from disjoint copies of a smaller tree. We first describe how a service that connects several copies can be charged even if the policy has no advance commitment to a root.

\subsection{Construction and accounting}

A trial has a designated attachment vertex, total tree length $W$, and an upper bound $T$ on the last arrival relative to its start. Set $M=W+T$. Any revealed prefix has offline cost at most $M$, by one whole-tree service at the horizon. At level zero join the attachment vertex to one root by a unit edge and release one request at the attachment vertex at time zero.

To form the next level, join the attachment vertices of $B$ disjoint copies to a new hub by edges of length $L$. The hub becomes the new attachment vertex. Only the old roots are available for service. Use at most $H$ half-open rounds, each of length $T+L$. Each participating child starts a trial at the beginning of a round, with no arrivals after local time $T$ in that round. The new parameters satisfy
\[
 W'=B(W+L),\qquad T'=H(T+L),\qquad M'=W'+T'.
\]
For any service assigning a request in a child, call it internal to the child if the root and all assigned requests lie there, and external otherwise. Internal actions can be projected to the child by pruning unused edges. A service using a root in a child without assigning any request there does not count as an action for that child.

Observe each child up to its first \emph{retirement}. This occurs when an external service assigns one of its requests, or when a request is pending just before a round ends. Test the latter before the next arrivals and before all services at the boundary. Order simultaneous services consistently. Count internal actions during observation, ending strictly before the retiring action or boundary. A clean round ends with no pending request and no retirement. In particular an observed trial always starts empty.

\begin{lemma}\label{lem:charge}
For every completed schedule, the counted internal costs plus $L$ per retired child are at most the total cost.
\end{lemma}
\begin{proof}
A retiring external service pays for the child's attachment edge. For a retirement at a boundary, follow one pending request to its eventual service. An external service again pays the edge. An internal service pays at least $L$ in delay since the request arrived by local time $T$. This service is outside the counted internal actions. A common external service pays distinct attachment edges for all charged children, including the child of its chosen root if that child supplies an assigned request. An internal wait is charged to just one child.
\end{proof}

\subsection{A uniform bound on the loss at interruption}

For the deterministic construction use $T=0$ at level zero and
\[
 B=H=16,\qquad L=3M,\qquad M'=7BM=112M.
\]
Run the child adversaries in parallel for all $H$ rounds in each child until it retires. Upon retirement cancel only future releases in that child. In particular all releases at the time of an external service have already occurred. The adversary uses only the history in each child up to the current cut.

\begin{lemma}\label{lem:prefix}
At level $j$ let $a=1/2+j/8$. For every response to this adversary, at every cut with revealed input $X$ and cost $C$ already paid in the trial,
\begin{equation}\label{eq:prefix}
 C\ge a\OPT(X)-M .
\end{equation}
For the full trial after all releases and eventual completion,
\begin{equation}\label{eq:surplus}
 \ALG\ge a\OPT+M/8 .
\end{equation}
Cuts include the instant after releases before any service, the instant before an external action, and the left limit at a round boundary.
\end{lemma}
\begin{proof}
The unit request gives both statements at level zero. Suppose they hold at level $j$. Use a single global event order for all children, breaking simultaneous services in the order chosen by the policy. At a parent cut, partition the revealed requests in each child into completed clean trials and at most one remaining piece. This last piece can be the current trial prefix or the prefix frozen at retirement. At a retiring external action use the cut just before that action. A timeout uses the left limit at the boundary. Subsequent actions on a frozen piece can only increase the cost paid.

The projection up to each cut is a possible response to the child adversary. It may use information from other children, since the statements hold for every transcript. Apply \eqref{eq:surplus} to the clean trials and \eqref{eq:prefix} to the remaining pieces. The separate offline schedules are feasible together, even when their times coincide. Consequently the parent cost paid at the cut satisfies
\[
 C'\ge a\sum_{\rm pieces}\OPT(\text{piece})-BM
      \ge a\OPT(X')-BM .
\]
Since $\OPT(X')\le M'=7BM$, this implies \eqref{eq:prefix} with $a'=a+1/8$ and $M'$.

Now consider a completed parent trial. A child that never retires earns a surplus of at least $HM/8=2M$ above $a$ times its separate offline costs. A retired child loses at most $M$ on its interrupted piece and earns $L=3M$ by Lemma~\ref{lem:charge}, again giving at least $2M$ in surplus. Summing yields
\[
 \ALG'\ge a\OPT'+2BM\ge (a+1/8)\OPT'+M'/8 ,
\]
since $\OPT'\le M'$ and $M'/4\le 2BM$. This proves both inductive statements.
\end{proof}

The prefix inequality is what permits constant branching. An interruption loses at most $M$ even as the ratio grows. Charging the whole offline cost of the interrupted piece at multiplier $a$ without crediting the work already done would instead lose up to $aM$. At height $h$ there are $16^h$ roots, giving an $\Omega(\log k)$ lower bound. For any fixed deterministic policy the interaction defines a finite witness input.

\subsection{An oblivious distribution for randomized algorithms}

Here retirement only stops the accounting. We sample all future rounds and child inputs independently of the policy's actions, including inputs for children that will retire. A common random stopping time for the branches lets the offline schedule choose between many small purchases and a single large purchase.

\paragraph{Distribution and scales.}

Fix the target height $h\ge1$ and use
\[
 m=100(h+1)^2,\quad B=m^3,\quad H=m^2,\quad q=1-1/m .
\]
Use $W=T=A=1$ at level zero, where $A$ is a lower bound on expected cost. At a parent set $L=(m+4)A$ and $A'=B(m-1)A$. Inductively $A\le M\le4A$. Indeed $M'\ge BL>A'$ and
\begin{equation}\label{eq:scale}
 M'\le B(m+8)(1+1/m)A\le B(m+10)A\le4A'.
\end{equation}
Draw the number $N$ of rounds, common to all $B$ children, with
\[
 \Pr[N\ge s]=q^{s-1}\qquad(1\le s\le H),\qquad N\le H .
\]
Independently draw a fresh child input for every child and every round. Only the first $N$ rounds are released. Children share the same continuation coins. Their input draws are mutually independent and independent of those coins. Labels are assigned in revelation order, so neither the labels nor the clock reveal whether a further round exists. Equivalently, toss a continuation coin after each round below the cap. Each trial has finite support.

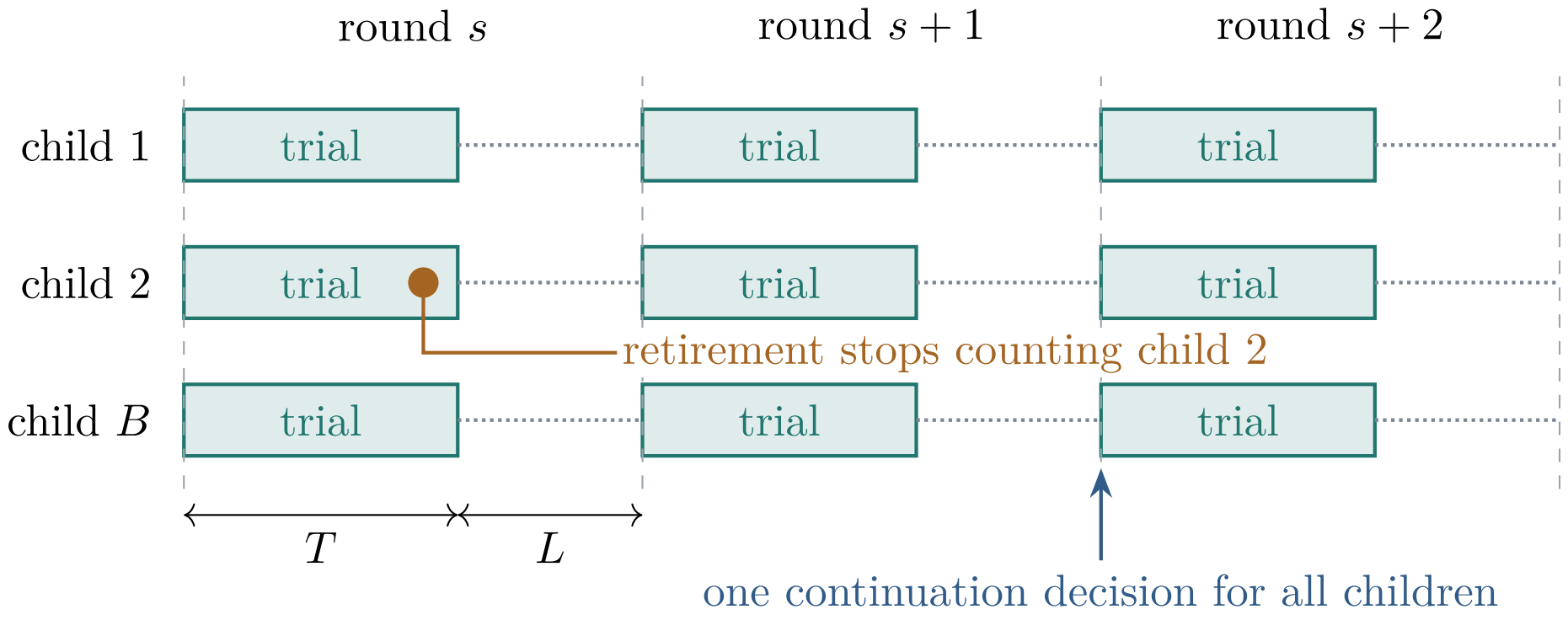
\begin{figure}[ht]
\centering
\begin{tikzpicture}[x=1cm,y=1.08cm,font=\small]
\foreach \y/\i in {2/1,1/2,0/B}{
 \node[anchor=east] at (-.12,\y) {child $\i$};
 \foreach \x in {0,3.6,7.2}{
   \fill[PaperTeal!14] (\x,\y-.26) rectangle (\x+2.15,\y+.26);
   \draw[PaperTeal,thick] (\x,\y-.26) rectangle (\x+2.15,\y+.26);
   \node[PaperTeal] at (\x+1.075,\y) {trial};
   \draw[PaperInk!60,densely dotted,thick] (\x+2.15,\y)--(\x+3.6,\y);
 }}
\foreach \x in {0,3.6,7.2,10.8}{\draw[PaperInk!45,dashed] (\x,-.5)--(\x,2.5);}
\foreach \x/\i in {1.8/s,5.4/s+1,9/s+2}{\node at (\x,2.87) {round $\i$};}
\draw[<->] (0,-.69)--(2.15,-.69) node[midway,below] {$T$};
\draw[<->] (2.15,-.69)--(3.6,-.69) node[midway,below] {$L$};
\fill[PaperAmber] (1.88,1) circle(3.4pt);
\draw[PaperAmber,thick] (1.88,1)--(1.88,.49)--(3.4,.49);
\node[anchor=west,PaperAmber,fill=white,inner sep=1pt] at (3.4,.49) {retirement stops counting child 2};
\draw[PaperBlue,thick,-{Stealth}] (7.2,-1.02)--(7.2,-.35);
\node[below,PaperBlue] at (7.2,-1) {one continuation decision for all children};
\end{tikzpicture}
\caption{Three realized rounds in the oblivious distribution. Child 2 retires during round $s$. Its subsequent trials still generate requests. The silent gap allows a simulation of the current round without learning the next continuation decision.}
\label{fig:rounds}
\end{figure}

\paragraph{The ratio at the next height.}
Define
\begin{equation}\label{eq:permit}
 f(x)=\frac{x}{1-e^{-x}},\qquad S_0=1,\qquad
 S_{j+1}=f(S_j),\qquad r_j=\lambda^j S_j,\qquad \lambda=1-100/m .
\end{equation}
Up to indexing, $S_j$ is the lower-bound sequence for $j+1$ permit types in \citet[Lemma~11 of the full version]{ct}. We derive the comparison for our distribution directly. The finite height and the cost of connecting the branches account for the factor $\lambda^j$. Since $0<f(x)-x=x/(e^x-1)\le1$ for $x>0$, we have $1\le S_j\le j+1$. Bernoulli's inequality gives $r_j\ge1-100h/m\ge3/4$ for $j\le h$.

\begin{lemma}\label{lem:dist}
At level $j$ write $r=r_j$. Every deterministic causal response on the support that completes each input satisfies
\begin{equation}\label{eq:distribution}
 \E[\ALG]\ge A,\qquad \E[\OPT]\le A/r .
\end{equation}
The policy may know the distribution and the horizon bound, and may start with any fixed memory and clock offset independent of the trial draw.
\end{lemma}
\begin{proof}
At level zero the request costs at least one and can be served for one. Assume \eqref{eq:distribution} for the child distribution.

\paragraph{An observed trial.}
At the start of round $s$, condition on the history strictly before its releases, on $N\ge s$ and on the child still being under observation. Denote this information by $\mathcal H$. None of it reveals the current child draw, even though observation events in different children can be dependent (Figure~\ref{fig:rounds}). Let $P$ denote the internal cost counted in this trial and $I$ its retirement indicator. We claim
\begin{equation}\label{eq:observed}
 \E[P+MI\mid\mathcal H]\ge A .
\end{equation}
Fix the other children's independent inputs in this round. Simulate the global policy from its given history, using the isolated child's arrivals as they are revealed. Reproduce its internal actions on the child, pruning unused edges. If an external action assigns a child request by local time $T$, stop reproducing actions just before it and clear everything remaining, including subsequent arrivals, in one batch at $T$ for at most $M$.

Otherwise, process all arrivals at $T$ and simulate the policy through the silent gap up to, but excluding, the next boundary. No arrival can occur inside the gap. The simulation therefore needs only information available at $T$, even in the last round, since there is no end signal.

If the child does not retire, execute its simulated internal actions at $T$ in their original order. Every request is available and moving the actions earlier only reduces waiting. If an external service takes a child request in the gap or a request remains pending at the left limit of the boundary, discard the simulated gap actions and clear the residual demand at $T$ for at most $M$. In either case the isolated policy costs at most $P+MI$. Applying the child guarantee for each fixed independent environment and averaging proves \eqref{eq:observed}.

\paragraph{Unobserved rounds.}
For one child let $J$ count the observed trials, including a retiring trial, and let $D_*$ indicate retirement by the end of the realized rounds. Multiply \eqref{eq:observed} by the probability of observation and sum over rounds. There is at most one retirement. Adding the charge in Lemma~\ref{lem:charge} gives an expected contribution of at least
\[
 A\E[J]+(L-M)\E[D_*].
\]
Retiring in round $s$ is determined before the next boundary. Conditional on this event and $N\ge s$, the continuation coins after round $s$ retain their original law. Thus the conditional expected number of remaining rounds is at most $\sum_{i\ge1}q^i=m-1$. It follows that
\[
 \E[N-J]\le(m-1)\E[D_*],\qquad L-M\ge mA .
\]
In particular, this calculation conditions on retirement before the next boundary, without conditioning on the final value of $N$. The contribution covers $A\E[N]$ for this child. Since $q^H\le e^{-m}\le 1/m$, we have $\E[N]=m(1-q^H)\ge m-1$. Summing over children gives $\E[\ALG']\ge A'$.

\paragraph{Offline schedules.}
The offline schedule can choose a plan after seeing $N$. Conditional on $N$, separate child schedules have expected cost at most $BNA/r$, and one whole-tree service costs at most $B(m+10)A$ by \eqref{eq:scale}. With $s=\lceil(m+10)r\rceil$, choosing the better alternative yields
\begin{equation}\label{eq:offline}
 \E[\OPT']\le \frac{BA}{r}\E[\min\{N,s\}]
             \le\frac{BmA}{r}(1-q^s).
\end{equation}
Indeed $\E[\min\{N,s\}]=\sum_{i=1}^{\min\{s,H\}}q^{i-1}\le m(1-q^s)$. Since $\ln q\ge-1/(m-1)$ and $s\le(m+10)r+1$,
\[
 q^s\ge e^{-r}\exp\left(-\frac{11r+1}{m-1}\right),\qquad
 \frac{1-q^s}{1-e^{-r}}\le
 1+\frac{11r+1}{(m-1)(e^r-1)}\le 1+\frac{13}{m-1}.
\]
The last step uses $r\ge3/4$ and $e^r-1\ge r$. Dividing $A'$ by the upper bound in \eqref{eq:offline} gives at least
\[
 r\frac{1-1/m}{1-q^s}
 \ge f(r)\frac{1-1/m}{1+13/(m-1)}
 \ge\lambda f(r)
 \ge\lambda^{j+1} f(S_j)=r_{j+1}.
\]
For the middle inequality, the loss in the fraction is at most $1/m+13/(m-1)\le100/m$. The last inequality uses that $f(x)/x$ decreases and $r=\lambda^j S_j$. This proves the induction.
\end{proof}

Fix the random tape of an online algorithm. Since the support is finite, almost-sure completion on each input implies completion on the whole support outside a common null set. The argument applies to such tapes, as the simulated child policies clear all remaining requests by the known horizon. Write $X$ for the input and $\omega$ for the independent tape. Averaging over tapes gives
\[
 \E_X\bigl[\E_\omega[\ALG(X,\omega)]-r\OPT(X)\bigr]\ge A-r(A/r)=0.
\]
Some input in the support therefore has expected online cost at least $r$ times its offline cost. The input is fixed independently of the realized tape. 

\paragraph{Converting height to the number of roots.}
We include elementary estimates to track the leading logarithm. Set $u=S_{j+1}-S_j=S_j/(e^{S_j}-1)\le1$. Using $u\le e^u-1\le2u$,
\[
 S_j\le e^{S_{j+1}}-e^{S_j}
 \le \frac{2S_j}{1-e^{-S_j}}\le4 S_j.
\]
The upper bound and $S_j\le j+1$ give $e^{S_h}=O((h+1)^2)$. Thus $S_h-r_h\le(100h/m)S_h=o(1)$. On the other hand $e^{S_j}\ge e+j$. Summing the lower bound once more gives
\[
 e^{S_h}\ge e+\sum_{j=0}^{h-1}\ln(e+j)\ge h\ln h-O(h),
 \qquad r_h\ge\ln h+\ln\ln h-o(1)
\]
as $h\to\infty$. At height $h$ there are $k_h=[100(h+1)^2]^{3h}$ roots. For $k_h\le k<k_{h+1}$ we have $\ln k\le (6+o(1))h\ln h$. After padding, this gives a lower bound of $\ln\ln k-\ln 6-o(1)$, in particular $\ln\ln k-O(1)$.

\subsection{Arbitrary root counts and additive constants}

For a given $k$, take the tallest construction in the relevant family with at most $k$ roots. If the old tree has total length $W$, attach the extra root leaves at the top hub by edges of integer length $W+1$. On inputs using only old sites, a service from a new root can switch to an old root and buy the whole old tree at no greater cost. Simulating the larger policy with this replacement transfers the lower bound. Consecutive heights have comparable logarithms of their root counts. The trivial lower bound of one handles bounded $k$.

For an additive constant fixed on the tree, repeat trials on the same tree. In the deterministic case use up to $Q$ trials with gap $G=(a+1)QM+M$ after each horizon, rounding up if needed. Stop releasing further trials if a request survives to the next boundary. Its eventual delay is at least $G$ while the offline cost is at most $QM$. Otherwise the clean trials give total cost at least $a\OPT+QM/8$ by Lemma~\ref{lem:prefix}. In either case the excess over $a\OPT$ grows with $Q$.

In the randomized case draw all $Q$ trials independently, with gap $G=QM+M$. The product support is finite, so we may again fix a tape on which the policy completes every input in the support. Observe through the first boundary with pending demand, keeping all later releases unchanged. Apply \eqref{eq:observed} to the entire tree with a timeout as the sole retirement event. If $J$ trials were observed and $D_*$ indicates a timeout, then $Q-J\le QD_*$. The eventual waiting payment of at least $G$ on a timeout is distinct from all observed actions. After the $M$ loss, $G-M\ge QA$ covers every omitted trial. Thus expected cost is at least $A\E[J]+(G-M)\E[D_*]\ge QA$, whereas expected offline cost is at most $QA/r$. For any $0\le\rho<r$ the expected excess over $\rho\OPT$ is at least $QA(1-\rho/r)$, which exceeds every fixed additive constant for large $Q$. Averaging over tapes and then over inputs selects a fixed input with at least this expected excess. This completes Theorem~\ref{thm:main}.

\section{Rooted Steiner forests on finite metrics}\label{sec:metrics}

For each opening fee $c_f>0$ attach a new leaf at distance $c_f$ from $f$ and move the root to this leaf. Extend distances by shortest paths. In the graph realization of the metric, the incident edge pays the opening fee. No path between old vertices needs the new leaf, and any metric shortcut to the leaf can be expanded through its incident edge. Free roots stay in place. The two formulations have identical optimum values and a service in either one can be implemented in the other at no extra cost. Thus we work on the augmented finite metric $(X,d)$ with free roots $R$. As in Section~\ref{sec:common}, every service chooses one root and incurs its own maximum delay. Even when two services are simultaneous, they buy their networks separately.

\begin{theorem}\label{thm:metrics}
Let $s=\lceil\log_2 k\rceil$, $D=2+\lceil\log_2(s+1)\rceil$ and $H_k=\sum_{j=1}^k1/j$. For shared connections in a finite metric there is a strict deterministic $(k+2)$-competitive algorithm and a strict randomized $O(H_kD)$-competitive algorithm against an oblivious adversary. Offline there is an $O(H_k)$-approximation in expectation. These algorithms run in polynomial time on rational inputs. If the metric is induced by a connected graph on the given points with $b$ edges outside a spanning tree, there are also strict ratios $O((1+b)(1+s))$ deterministically and $O((1+b)D)$ with randomization.
\end{theorem}

The lower bounds in Section~\ref{sec:lb} carry over since replacing metric edges by their paths in the original tree preserves connectivity and cannot increase total length. The bounds therefore match in order for any bounded $b$. Adding fee edges preserves $b$.

\subsection{A single timer}
For a pending set $P$ let $W(P)$ denote the cheapest forest connecting every request to some root. Identify the roots, take shortest paths, and compute a minimum spanning tree (aka MST) of the request points and the identified root in the resulting metric. Its length $m(P)$ satisfies $W(P)\le m(P)\le 2W(P)$. Lift shortest paths and split at roots for the first inequality. Double a contracted optimal network and shortcut the resulting walk for the second.

From the first pending arrival $u$ keep the running maximum $q$ of $m(P)/2$ over prefixes of this busy period. Then $q\le W(P)$ by monotonicity of $W$. At oldest age $q$, after processing any ties, serve all requests via the current lifted tree. Split it into at most $k$ rooted batches by taking a multi-source spanning forest and consolidating at each root. The cost is at most $(k+2)q$. The threshold is bounded on any finite stream.

Let $V$ denote the union of offline waiting intervals, each from its earliest arrival to its service, right endpoint excluded. In one online period $I=[u,t)$, if $y\in I\setminus V$, all arrivals since $u$ through $y$ have already been served offline within $I$. Their spatial payments dominate $W(P_y)\ge q_y>y-u$. Taking the supremum over such $y$ when any exist bounds the measure of $I\setminus V$ by offline spatial spending in $I$. The remaining measure is covered by $V$. Sum over disjoint periods to get $\sum q\le\OPT$. Periods of zero length are free.

If an entire forest pays just one maximum wait, this proof gives a ratio of three, or two with an exact oracle for $W$ \citep{cover}. In the separate-charge model the $k$ in the bound pays for as many as $k$ waiting intervals. To reduce this payment we will use the randomized routing policy of Section~\ref{sec:covers}. Its application requires a tree on which the connection price can still recognize the cost of serving many points at a single vertex.

\subsection{An online interval construction}

Several metric points can occupy one vertex of an auxiliary tree. Their local connection price must be submodular on arbitrary subsets, but a constant upper comparison is needed only for intervals in local arrival order.

In one such group fix an anchor $p\in X$ and index occurrences by their order of arrival, with a fixed order for ties. For a local index interval $[a,b]$, let $h(a,b)$ denote the maximum MST length on $p$ and the requests in any contiguous subinterval. Empty intervals have value zero. This function is monotone under inclusion and subadditive across adjacent intervals, since the two spanning trees both contain $p$. If $L(A)$ denotes the Steiner cost of the anchor and the points of $A$, then
\[
 L([a,b])\le h(a,b)\le 2L([a,b]).
\]

\begin{lemma}\label{lem:metricinterval} One can maintain a normalized monotone submodular function $F$ on all revealed labels. Its values on old subsets never change. It satisfies $L(A)\le F(A)$ for all $A$, with a polynomial-time realization of cost at most $F(A)$, and $F([a,b])\le 8L([a,b])$.

\end{lemma}
\begin{proof} At local arrival $j$ append weight $w_j=h(j,j)$. Reduce weights in fixed order, each as much as possible, retaining nonnegativity and
\[
 w([a,b])\ge h(a,b)-h(b+1,j)\qquad(1\le a\le b\le j).
\]
Old requirements only relax. Those ending at $j$ follow before reduction from the previous suffix bounds and adjacent subadditivity. Each positive weight ends in a tight interval. Later reductions in the same pass preserve tightness. Write $W_i(j)$ for the final weight on $[i,j]$ at stage $j$. For all $i\le j$,
\[
 h(i,j)\le W_i(j)\le 4h(i,j).
\]
For the upper bound, among tight intervals starting before $i$ and reaching $i$, take one $[a,b]$ with furthest right endpoint if one exists. Its portion from $i$ has weight at most $h(a,b)-h(a,i-1)+h(i,j)\le 2h(i,j)$. Cover the remaining positive indices of the suffix by an inclusion-minimal family of tight intervals contained in $[i,j]$. No three overlap since one of three intervals meeting at a point is redundant. Thus they split into two disjoint families by greedy coloring in left endpoint order. Within either family the sum telescopes to at most $h(i,j)$ since
\[
 w([a,b])=h(a,b)-h(b+1,j)\le h(a,j)-h(b+1,j).
\]

Set $g(i,j)=\max_{i\le t\le j}W_i(t)$. Extending the right endpoint adds candidates for the maximum. Moving the left endpoint earlier only adds nonnegative weights to each old candidate. Thus $g$ is monotone under inclusion, and the suffix bounds give $h\le g\le4h$. We next show submodularity on intersecting intervals. Indeed for $a\le c\le b\le d$, if a maximizer $t$ for $g(a,d)$ exceeds $b$, choose a maximizer $v$ for $g(c,b)$. Then
\[
 W_a(t)-W_c(t)\le W_a(v)-W_c(v)
\]
since old weights can only decrease. This proves $g(a,d)+g(c,b)\le g(a,b)+g(c,d)$. When $t\le b$ it follows from monotonicity.

Define $F(A)$ as the minimum cost of covering $A$ by index intervals priced by $g$. Extra indices are allowed. Each interval pays for its MST through the anchor, so the union realizes the required service. The comparison on intervals follows from using a single interval. Truncating intervals at the old right endpoint proves prefix stability. Monotonicity and normalization are immediate. To prove submodularity take internally disjoint optimal covers of two sets, merging overlaps within each first. Replace properly crossing intervals by union and intersection. Cost never increases, pointwise multiplicities stay fixed and the sum of squared cardinalities strictly increases. The resulting laminar multiset has depth at most two. Its outer intervals cover the union and the second layer covers the intersection, including identical copies counted separately. The minimum interval cover can be found by a dynamic program taking the first uncovered index and trying each right endpoint, then continuing with the next uncovered index. \end{proof}

\subsection{A random tree using only root centers}

Use the permutation and radius idea of \citet{frt}. For a singleton metric serve immediately. Otherwise fix levels $J$ down to $j_0$ with $2^J$ at least the diameter and $2^{j_0+1}$ less than the minimum positive distance. Draw a uniform permutation of the roots and an independent uniform $\beta\in[1,2)$. At level $i$ let $\pi_i(x)$ denote the first root within $\beta 2^i$ of $x$ or a null symbol if none exists. The address of $x$ is the sequence from the top down to its last nonnull winner, excluding null symbols. Form the tree of all nonempty address prefixes. Write $T$ for this tree and $d_T$ for its metric. The top winner is common. Each node has its last winner as its representative. An edge to a child at level $i$ has length $8\cdot 2^i$. Its endpoint representatives are within $6\cdot 2^i$ by using a point realizing that prefix. The $k$ roots occupy distinct bottom leaves. A request can lie at an internal node. Take $J$ and $j_0$ as close together as these conditions allow. The number of levels is polynomial in the input bit length.

For two points put
\[
 Z(x,y)=\sum_{i=j_0}^J 2^i {\bf1}\{\pi_i(x)\ne \pi_i(y)\}.
\]
Rank roots by $a_r=\min(d(x,r),d(y,r))$ with fixed tie order, and put $b_r=\max(d(x,r),d(y,r))$. For a mismatch the first root of the union of the two balls must satisfy $a_r\le\beta 2^i<b_r$. Conditional on the radius, its probability of being first is at most the reciprocal of its rank. After multiplication by $2^i$ and integration over $\beta$, the contribution of $r$ is at most the length of $[a_r,b_r)\cap[2^i,2^{i+1})$ divided by its rank. These intervals are disjoint across scales and $b_r-a_r\le d(x,y)$. Summing over levels and then ranks yields
\[
 \mathbb E[Z(x,y)]\le H_k d(x,y).
\]
For different addresses the largest mismatching level $t$ gives tree distance at most $32\cdot 2^t$ by geometric summation. Each endpoint is within $4\cdot 2^t$ of its own representative, even if its address ends at level $t+1$.

Call the points mapped to $v$ its \emph{fiber} and use Lemma~\ref{lem:metricinterval} there with the representative as anchor. Write $L_v$ and $F_v$ for the corresponding costs. Update the weights once per arrival, before routing. Each fiber uses its full arrival order, including labels sent to other queues. By prefix stability every queue sees the restriction of the same function $F_v$ throughout the run.

\subsection{Projecting an offline schedule}

Move each service to the last arrival in its batch. For one service of spatial length $W$ double its network and shortcut the walk to the chosen root, all its request occurrences, and the root again. Total metric length is at most $2W$. In the auxiliary tree connect successive addresses. Within each maximal run of equal addresses, connect consecutive points and attach the first to its representative. The initial run starts at its own representative. At each change both the tree distance and the new attachment are charged to the corresponding $Z$. Thus the expected tree length plus the sum of local $L_v$ costs is at most $2(1+36H_k)W$. The time span is unchanged.

The local upper bound in Lemma~\ref{lem:metricinterval} applies to intervals. For instance, three consecutive labels at one vertex might belong to batches $B,B',B$ in that order. Paying for the interval of $B$ could also pay for an expensive point of $B'$. The projection gives a way to remove such interleaving before applying the lemma.

Keep a connected support containing a root, its assigned labels and their time span for each projected service. Whenever two supports intersect and their closed spans overlap, unite them, retain either root and take the hull of the spans. This cannot increase tree length, total span or local Steiner costs. Repeat to exhaustion. At each vertex the labels assigned to any remaining service are now contiguous in that fiber's order. An intervening occurrence assigned elsewhere would force a further merge, including at a tie. Hence changing $L_v$ to $F_v$ costs at most a factor eight in aggregate.

Write $\delta(v)$ for distance to the nearest root in the auxiliary tree. For a connected subtree $S$, time interval $I$ and chosen nonempty set $A$ of occurrences in $S\times I$, use the cover price
\[
 c(S,I,A)=w(S)+\max_{v\in S}\delta(v)+|I|+\sum_v F_v(A_v).
\]
Here $A_v$ is the part of $A$ at $v$. Since each projected support contains a root, its maximum distance is at most its length. Consequently the minimum total cover value $C$ satisfies
\[
 \mathbb E[C]\le 16(1+36H_k)\OPT.
\]
Only this comparison uses the interval upper bound. Online batches may contain arbitrary subsets of the local arrival order.

\subsection{Running the tree algorithm on selected labels}

We adapt the routing argument of Section~\ref{sec:covers} and the timer of Lemma~\ref{lem:timer}. In every recursive region keep the same global $\delta$ and the same functions $F_v$ restricted to available labels. A cover object contains only its explicitly selected labels. At a splitting vertex $z$ multiply the entire price by $\alpha$ if $z\in S$.

Two objects sharing a label admit union and intersection objects. Use the tree union and intersection, the time hull and intersection, and the union and intersection of selected sets. The sum of costs cannot increase by edge inclusion-exclusion, overlapping time intervals, the maximum inequality and submodularity of the $F_v$. If both supports contain $z$ the discount applies to both new objects. If only one does, the union receives the discount, and its undiscounted cost dominates that of the old discounted object. Otherwise neither receives it.

On insertion deposit the smallest residual price of a covering object containing the new label, subtracting prices only on selected old labels. A zero deposit is feasible by monotonicity, and prefix stability fixes every old constraint. The minimizing object is tight. Merge objects sharing a label until the cover is disjoint in labels. Each merge preserves tightness by feasibility on the union and intersection. The result is optimal and preserves containment of every earlier object. At full price on the entire tree, the final objects also give an offline schedule. Connect each support to a nearest root from any vertex of the support, realize the local prices by Lemma~\ref{lem:metricinterval}, and serve the selected labels at their last arrival. This costs at most $C$, proving the offline guarantee.

For online routing send the new label to $z$ if its resulting object contains $z$ in its support. Otherwise pass it to the corresponding child.

Let $C_j$ denote the optimal cover value at $\alpha=j/D$. Save the object for each local assignment at its insertion. Its selected labels contain no prior central assignment, since that assignment is still in a disjoint central object. Since the support avoids the separator, all its labels therefore went to the same child. Merging the saved objects within each child shows that the sum of child optima is at most $C_j$ by disjoint tightness. Central assignments are covered by final central objects. Their undiscounted total is at most $D(C_j-C_{j-1})$ by evaluating the same cover one step lower.

In particular $C_0=0$ since a zero-price object can extend to $z$. The argument uses intersections of selected label sets, even when two spatial supports overlap at other locations.

A queue at vertex $b$ uses the price on nonempty sets
\[
 p_b(A)=\delta(b)+w(\operatorname{hull}(\{b\}\cup\{v:A_v\ne\varnothing\}))+\sum_v F_v(A_v).
\]
Connect $b$ to a nearest tree root, replace each tree edge by the metric edge between its representatives and add the local interval trees. The representative of the chosen root is the root itself. Additional metric points are used only as Steiner points. This price is monotone and subadditive with value zero at the empty set, and is bounded by the undiscounted cost of a covering object containing $b$. Thus the fixed-queue timer costs at most twice its queue optimum.

The \emph{regional} representatives used for routing are vertices of $T$. They are distinct in role from the points of $X$ used to realize tree edges. Start with the $k$ root vertices. The representative recursion of Section~\ref{sec:covers} is unchanged. Split at a centroid of the representatives, retain those in each child and add its neighbor of the centroid. The identity $\delta(x)=\min_b(d_T(x,b)+\delta(b))$ persists since any escaping path uses that neighbor. There are at most $s$ splits along a path. With at most two representatives, allow each $b$ its own objects with $b\in S$ and replace $\max_{v\in S}\delta(v)$ by $\delta(b)$ in their prices. Deposit a common price for the available queues and assign to a minimizing queue. Any support can be extended to a representative from one of its points $x$ at total additional path and root toll $\delta(x)$. The local terms stay fixed. For each representative its tight objects merge on common labels, so its optimum is bounded by the total deposits. Together the two cost at most twice the cover value before timers.

For the random policy at each split use independent indices with probabilities $p_1=2/2^D$ and $p_j=2^{j-1}/2^D$ for $2\le j\le D$. Fix the input and condition on the sampled tree, including the point addresses and the representative map, and on the strict ancestor indices. This fixes the incoming labels and all fiber prices. The index at this split and all descendant indices retain their independent laws. For an induction coefficient $r\ge D$ the queue optima before timers cost in conditional expectation at most $r(2C_j-C_{j-1})$ given $j$. Averaging uses $C_0=0$ and gives at most $r(1+2^{1-D})C_D$. Starting at $D$ and iterating for at most $s$ splits gives at most $e^{1/2}DC$. Multiplying by two for the timers yields
\[
 \E[\ALG]\le 2e^{1/2}D\E[C]\le 32e^{1/2}D(1+36H_k)\OPT
\]
under exact sampling. The first expectation includes both the tree and the routing randomness. Only the tree affects $C$.

\paragraph{Implementation.}
For a fixed time window, discount and maximum-distance threshold, the best local reward at each vertex is found by weighted interval scheduling. An interval earns all eligible deposits in it minus the scaled $g$ value. Require coverage of the new label at its vertex. Disjoint intervals suffice by uncrossing. Indeed, an optimal interval cover of a chosen subset earns at most this interval profit, since all eligible deposits are nonnegative. Conversely one can select all eligible labels covered by the chosen intervals and pay at most their summed price. The vertex rewards feed the same connected subtree dynamic program as in Section~\ref{sec:covers}. Rational arithmetic uses polynomial bit lengths since local updates only add and subtract input costs and deposits use one denominator $D$ at each node.

For bounded-time random sampling, partition $[1,2)$ at the rational breakpoints $d(x,r)/2^i$. Sample cells by rounding cumulative probabilities down on a dyadic grid finer than the smallest positive cell probability, using an interior representative of the selected cell. Each cell then has probability at most twice its original mass.

Independently, take the smallest power of two $N>k!$ and draw $U$ uniformly from $\{0,\ldots,N-1\}$. Use permutation number $\lceil(U+1)k!/N\rceil$ in lexicographic order, starting at one. Successive divisions of the zero-based rank by $(k-1)!,(k-2)!,\ldots,1!$ select the next unused root and pass on the remainder. This uses $O(k\log(k+1))$ random bits and avoids enumerating permutations. Each rank has probability at most $1/k!+1/N\le2/k!$. The joint probability of each cell and rank is therefore at most four times its ideal value. Since the tree is constant within a cell for a fixed permutation, the expected projection bound increases by at most this factor.

\subsection{Graphs with few edges outside a spanning tree}

Suppose a connected weighted graph on $X$ induces the metric. Fix a spanning tree $T$ and let $U$ contain the endpoints of all $b$ remaining edges. If $b=0$, use the tree algorithm directly. Otherwise partition $X$ by a nearest point of $U$ in $T$, breaking ties consistently. For $x,y$ in one part with center $u$, every path using an extra edge has length at least
\[
 d_T(x,U)+d_T(y,U)=d_T(x,u)+d_T(y,u)\ge d_T(x,y).
\]
Indeed its initial and final tree segments reach endpoints of extra edges. Thus distances inside a part are exact tree distances.

In each nonempty part $P$, for each root $r$ choose a point $p_r$ of $P$ nearest to it in the original metric. Add a root leaf at $p_r$ of length $d(r,p_r)$ to a private copy of $T$. Run the tree policy on the arrivals in $P$. Every virtual service lifts at its cost by using the original tree and connecting $p_r$ to $r$. For an offline batch rooted at $r$ with network length $W$ and a request in $P$, a doubled walk through its requests in $P$ has shortcut length at most $2W$ in $T$. For any such request $x$, the distance in $T$ from $x$ to $p_r$ is at most $2W$, and the leaf costs at most $W$. Thus this batch projects to each of at most $2b$ parts at spatial cost at most $5W$ with no increase of its individual time span. Summation and the two tree ratios give the stated bounds. If only the metric is supplied, retain pairs with no third point giving equality in the triangle inequality. These edges realize all distances by induction on distance and are necessary in every realization on $X$ with positive lengths.

\section{Individual connections on a metric}\label{sec:facilities}

We call one opening together with its assigned clients a \emph{star}. Moving a star to another site changes the distances paid by its clients. The surplus in \eqref{dual:compact-window} measures exactly what is left after those connections. We first give an offline algorithm that can move the clients of one star to another. Appendix~\ref{sec:predictions} uses its schedules to recover from an incorrect forecast.

\subsection{Choosing intervals offline}

An interval $I$ with arrival endpoints gives a copy $z=(f,I)$ of cost $c_f+|I|$. Its eligible clients are those arriving in $I$. Consider the linear program (aka LP) with opening variables $u_z$ and assignment variables $v_{iz}$ on eligible pairs,
\[
 \min \sum_z (c_f+|I|)u_z+\sum_{i,z}d(x_i,f)v_{iz},
 \qquad \sum_z v_{iz}=1,\quad 0\le v_{iz}\le u_z .
\]
Here $f$ and $I$ in each summand are the coordinates of $z$. The integral optimum equals $\OPT$. A batch uses its site and its arrival span, with identical copies merged. Conversely, serve each used copy at its last assigned arrival. The dual multiplier on $v_{iz}\le u_z$ must be at least $(y_i-d(x_i,f))_+$ for the assignment price $y_i$. These multipliers sum to at most $c_f+|I|$ at each copy, giving exactly~\eqref{dual:compact-window}. Negative assignment prices can be raised to zero.

\begin{theorem}\label{thm:offline}
A polynomial-time algorithm for individual connections returns prices $y$ feasible for \eqref{dual:compact-window} and a schedule of cost at most $3\sum_i y_i$, hence at most three times the LP optimum.
\end{theorem}
\begin{proof}
Increase the prices of all active clients at unit rate from zero. A copy is tight at equality in \eqref{dual:compact-window}. At a tight copy freeze any eligible active client as soon as its price is at least its distance to the site. Record this copy as its witness. Mark all simultaneous equalities before freezing and process to closure, including at zero.

The prices stay feasible since, after tightness, no eligible client can increase its surplus at that copy. Every client freezes since its singleton window imposes a finite upper bound. Write $C_z$ for the final set of strictly positive contributors to $z$. Scan tight copies in decreasing order of interval length. Retain a copy if it shares no positive contributor with a retained one. Otherwise map it directly to a conflicting retained copy. First assign every contributor of a retained copy there. These assignments are disjoint. Assign each remaining client to its retained witness or to the retained copy that rejected its witness.

If $z=(f,I)$ with $I=[u,v]$ is retained, every interval mapped to it meets $[u,v]$ at a contributor and has length at most $v-u$. Hence all assigned arrivals lie in $[u-(v-u),v+(v-u)]$. Open once at the latest assigned arrival, skipping empty copies. Tightness gives
\[
 c_f+3|I|+\sum_{i\in C_z}d(x_i,f)\le3\sum_{i\in C_z}y_i.
\]
A remaining client $i$ assigned to its own witness pays at most $y_i$ for connection. For a rejected witness at $g$, choose a contributor $j$ common to that witness and its blocking copy at $f$. Client $j$ froze no later than the time the witness became tight, and $i$ froze no earlier. Thus $y_j\le y_i$ and
\[
 d(x_i,f)\le d(x_i,g)+d(x_j,g)+d(x_j,f)\le y_i+2y_j\le3y_i .
\]
This pays for each client exactly once.

There are at most $k n^2$ copies for $n$ occurrences. The next event follows by scanning the breakpoints of each piecewise linear surplus sum and the distance thresholds of tight copies. Each positive-time event freezes at least one client. Divisions use slopes at most $n$, so a common denominator gains at most $O(\log(n+1))$ bits per event beyond the input denominator.
\end{proof}

\subsection{Choosing intervals online}
An online policy cannot wait for all the copies to be known. We enforce the same surplus bound by limiting the rate at which a site receives contributions.

Consider a site $f$ and the clients of an offline star with arrivals in $[u,v]$. If their combined rate of contribution to $f$ is at most one and their contributions stop by $v+c_f$, the total is at most $v-u+c_f$. This is precisely the allowance in~\eqref{dual:compact-window}. The online algorithm can enforce the rate bound without knowing which clients will eventually belong to this star.

The second task is to use the prices to serve actual clients. A client whose price has stopped growing may still wait to join a group. This freedom lets us combine several clients without restarting their price computations. We allow arbitrary nonnegative fees. Distances, dates and fees are rational.

\begin{theorem}\label{thm:facility}
Ephemeral facility location with maximum delay on finite metrics admits
a deterministic algorithm of strict competitive ratio $33.5$ and a
randomized algorithm of strict expected ratio $100/3$ against an oblivious
adversary. Both run in polynomial bit time without knowing the input length
or receiving an end signal. The randomized algorithm uses eleven fair
bits for the entire input.
\end{theorem}

The algorithm assigns each client a tentative site and a time interval in which it may join a nearby group. Only the calendar of intervals uses randomness. We call the client that initiates a group its leader.

\subsection{Prices and virtual completion}
We first compute a connection budget and a waiting time for each client.
This virtual process runs independently of every physical decision.
Write $d_{ij}=d(x_i,x_j)$. Initialize $p_i(a_i)=\min_{f\in F}d(x_i,f)$.
Freeze $p_i=p_i(t_i)$ at the first time $t_i\ge a_i$ at which a witness
$f_i$ satisfies
\begin{equation}\label{eq:witness}
 c_{f_i}\le t_i-a_i,\qquad d(x_i,f_i)\le 5p_i(t_i).
\end{equation}
Use a fixed order on sites to break ties. Write $w_i=t_i-a_i$ and
$I_i=[a_i,t_i)$. A nearest facility qualifies by age $\max_f c_f$.
Serve each zero-age client immediately at its free witness.

At time $t$ let $A$ denote the clients still active after processing
arrivals and virtual completions. Grow their prices at rates given by
an optimal vertex of the following packing LP
\begin{equation}\label{eq:facility-rate}\begin{gathered}
 \max\ \sum_{i\in A} \nu_i
 \quad\text{subject to}\quad
 0\le \nu_i\le1,\\
 \sum_{i\in A:\ d(x_i,f)\le p_i(t)} \nu_i\le1
 \quad(f\in F).
\end{gathered}
\end{equation}
Use a fixed optimal vertex, for example by lexicographic tie breaking. Recompute at changes to $A$ or to any
constraint's membership. All thresholds include equality.

\paragraph{Example.}
Suppose $m$ clients arrive together at the only site, whose opening fee is $c>0$. Each initial price is zero. The constraint for that site is $\sum_i \nu_i\le1$, so the sum of the prices increases at rate one. The site qualifies for all clients at time $c$ after their arrival. Even if a tie rule puts the entire increase on one client, the final sum is $c$. Growing every price at rate one would instead give $mc$, although one immediate opening costs only $c$.

The example explains the upper constraint on the growth rate. Maximizing the total rate serves a second purpose. If several active clients are far enough apart that they do not compete for any site, growing just those clients at unit rate is feasible. The chosen rates therefore have at least this much total growth. We will use these two comparisons separately.

\begin{lemma}\label{lem:growth}
Let $G=\sum_i(p_i-p_i(a_i))$ denote the total growth. Then
$G\le\sum_i p_i\le\OPT$. Moreover, for any collection $S$ such that
\[
 i,j\in S,\quad i\ne j,\quad I_i\cap I_j\ne\varnothing
 \quad\Longrightarrow\quad d_{ij}>p_i+p_j,
\]
we have $\sum_{j\in S} w_j\le G$.
\end{lemma}
\begin{proof}
Consider an offline star at $f$ with arrivals in $[u,v]$ and let
$d_i=d(x_i,f)$ for its clients. Their excesses $(p_i(t)-d_i)_+$
start at zero. Their sum grows at rate at most one by the constraint
at $f$. An active client of age at least $c_f$ cannot grow above $d_i$,
since $f$ would already qualify. All excess growth thus occurs in
$[u,v+c_f]$. The same argument applies to all arrivals in any window
$[u,v]$ at any site $f$. Thus the final prices satisfy
\eqref{dual:compact-window}, proving the first assertion.

At any time the active members of $S$ have disjoint closed balls of
current price radii. Their indicator vector is feasible in
\eqref{eq:facility-rate}. Optimality bounds their number by the total
growth rate. Integration proves the second assertion.
\end{proof}

\subsection{Sharing an opening}
The order of virtual ages lets us bound the connection cost even when
two clients have very different prices. Give positive-age clients
priority in decreasing order of $w_i$, then increasing order of $p_i$,
then by arrival index. Write $j\prec i$ for higher priority. We have
\begin{equation}\label{eq:age-price}
 j\prec i\quad\Longrightarrow\quad 5p_j\le 5p_i+d_{ij}.
\end{equation}
For equal ages this follows from the tie rule. Otherwise $f_i$ is
affordable for $j$ just before $t_j$, since $c_{f_i}\le w_i<w_j$.
Continuity and the first witness rule give
$5p_j\le d(x_j,f_i)\le d_{ij}+5p_i$.

Call $i,j$ close if
\begin{equation}\label{eq:close-fac}
 d_{ij}\le p_i+p_j+3\min\{p_i,p_j\}.
\end{equation}
Both policies use a nested grid whose widths double at successive
levels. Let $W_i$ denote the least grid width at least $h w_i$, with
$h=1/2$ deterministically and $h=1$ for the randomized policy.
Let $s_i$ denote the first boundary of width $W_i$ \emph{strictly}
after $t_i$. The home $H_i=[s_i,s_i+W_i)$ is a possible reservation
for serving $i$ and other clients.

\begin{enumerate}
\item At the end of a leader's home, open its witness once for all clients
assigned to it. At home starts, process unassigned clients in decreasing
order of width, then in priority order. Join a close leader whose home
contains the current time if possible. Otherwise the client starts a new group
as its leader.
\item After processing starts, give each client completing virtually at
this time an early opportunity to join a close leader of higher priority
whose home contains this time. This includes leaders just created. A
client that does not join waits for its home start.
\end{enumerate}
Only positive-age clients use these rules. Always choose the highest
priority eligible leader. A client joins at most once. Since $s_i>t_i$,
all clients considered at a home start are known in advance.

\begin{lemma}\label{lem:facility-service}
Each client pays at most $17.5p_i$ for connection. A leader $r$ pays at
most $2w_r+2W_r$ for opening and delay. Close leaders have disjoint homes.
\end{lemma}
\begin{proof}
Every client joining $r$ has $r\prec i$. This is explicit for early
joins. At a home start, nesting and the processing order imply
$H_i\subseteq H_r$. Strictly greater width implies strictly greater
virtual age, and identical homes use the priority order. Thus
\[\begin{gathered}
 d_{ir}\le 4p_i+p_r\le 5p_i+d_{ir}/5,
 \\ d(x_i,f_r)\le d_{ir}+5p_r\le 5p_i+2d_{ir}\le17.5p_i .
\end{gathered}
\]
Leaders and zero-age clients use their own witnesses. A regular joiner
has waited at most $w_i+W_i\le w_r+W_r$ at assignment and an early
joiner at most $w_r$. Service follows within $W_r$, and $c_{f_r}\le w_r$.
If two close leaders had intersecting homes, the later one in the
processing order would have joined an available leader.
\end{proof}

\subsection{From virtual time to physical cost}
We group clients for the analysis so that the leaders in each group occupy
disjoint homes. The choice of clients entering this grouping will differ
between the two policies.

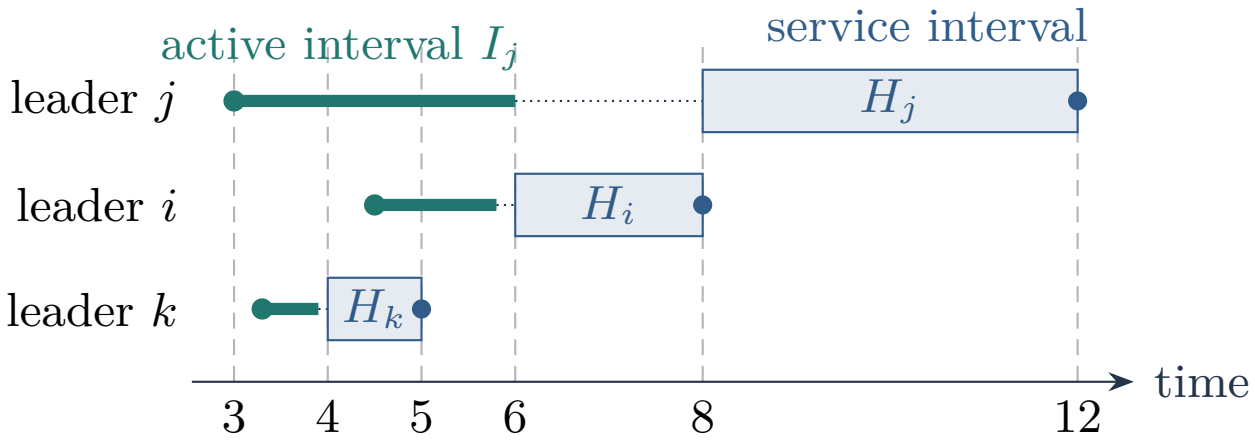
\begin{figure}[b]
\centering
\begin{tikzpicture}[x=.62cm,y=.86cm,font=\footnotesize]
\foreach \x in {3,4,5,6,8,12}{
 \draw[densely dashed,PaperInk!36] (\x,0) -- (\x,2.62);
 \node[below] at (\x,0) {$\x$};
}
\draw[-{Stealth},PaperInk] (2.55,0) -- (12.6,0) node[right] {time};
\foreach \y/\a/\t/\s/\b/\z in {2.16/3/6/8/12/j,1.36/4.5/5.8/6/8/i,.56/3.3/3.9/4/5/k}{
 \node[anchor=east] at (2.62,\y) {leader $\z$};
 \draw[PaperTeal,line width=2.3pt] (\a,\y) -- (\t,\y);
 \fill[PaperTeal] (\a,\y) circle(2pt);
 \draw[PaperInk,densely dotted] (\t,\y) -- (\s,\y);
 \filldraw[fill=PaperBlue!12,draw=PaperBlue] (\s,\y-.24) rectangle (\b,\y+.24);
 \node[PaperBlue] at ({(\s+\b)/2},\y) {$H_\z$};
 \fill[PaperBlue] (\b,\y) circle(1.8pt);
}
\node[above,PaperTeal] at (4.15,2.24) {active interval $I_j$};
\node[above,PaperBlue] at (10.4,2.46) {service interval};
\end{tikzpicture}
\caption{The unshifted calendar with $h=1$. The active intervals of $i$ and
$k$ both meet $I_j$. If the proof maps them to $j$, their three homes
must be disjoint. In this example they have lengths $2$, $1$ and $4$
for $i$, $k$ and $j$, respectively. Each service occurs at the right
endpoint of its home.}
\label{fig:facility-clock}
\end{figure}

Scan any subset of positive-age clients in priority order. Select $i$
unless an already selected $j$ satisfies
\[
 I_i\cap I_j\ne\varnothing,\qquad d_{ij}\le p_i+p_j .
\]
Map each skipped client to one such $j$ of highest priority and each
selected client to itself. Lemma~\ref{lem:growth} pays the selected
ages from $G$. For each $i$ mapped to $j$, we have
\begin{equation}\label{eq:facility-group}\begin{gathered}
 w_i\le w_j,\quad a_j<t_i<t_j+w_i,\\ 5p_j\le5p_i+d_{ij}\le6p_i+p_j .
\end{gathered}
\end{equation}
In particular $p_j\le 3p_i/2$. Any two clients $i,k$ mapped to $j$
satisfy $d_{ik}\le p_i+p_k+2p_j$, so they are close. This explains the
coefficient three in~\eqref{eq:close-fac}. The leaders in this group have
disjoint homes, all starting after $a_j$ and of width at most $W_j$
(Figure~\ref{fig:facility-clock}).

\paragraph{Deterministic calendar.}
Use widths $2^\ell$ with boundaries at integer multiples of the width,
and scan just the leaders. Fix a selected leader $j$ and measure time in units
of $W_j$. Write $q=w_j$, $z=t_j$, $b=s_j$ and $\delta=b-z$ in these
units. Then $1<q\le2$ and $0<\delta\le1$. By Lemma~\ref{lem:facility-service} each leader pays at most six times its width for opening and delay.

Other leaders completing before $b$ have homes starting by $b$ by nesting. Disjointness from $H_j$ puts these homes inside $[a_j,b)$, at cost at most $6(q+\delta)$. A completion in $[b,b+1)$ would have joined an available leader by the early rule, since $j$ has higher priority. If there is no later leader, including $j$ gives at most
\[
 6(q+\delta)+2q+2\le16q.
\]
Otherwise a leader completing at or after $b+1$ has $w_i>1+\delta$ by~\eqref{eq:facility-group}. Thus $W_i=1$, $\delta<q-1$ and $t_i<b+2$. All such leaders would have the same home $[b+2,b+3)$, so there is only one. Including it and $j$ gives at most
\[
 6(q+\delta)+4q+4<16q-2 .
\]
Restoring units and summing gives at most $16G$.

\paragraph{Randomized calendar.}
Here we scan \emph{all} positive-age clients. The groups are fixed by
the input before any calendar choices, even though the leaders in a group
can depend on those choices. Choose independent uniform integers
$K\in\{0,\ldots,31\}$ and $J\in\{0,\ldots,63\}$. For $\rho=47/46$,
use widths and boundaries
\[\begin{gathered}
 W=\rho^K2^\ell,\qquad W(\mathbb Z+u_\ell),\\ u_\ell=\frac{(2^{-\ell}J\bmod 63)}{63},\quad \ell\in\mathbb Z .
\end{gathered}
\]
The power of two in the residue uses modular inversion, so $2u_{\ell+1}-u_\ell$ is integral
and the grids nest. Conditional on $K$, each selected client's level is fixed. Multiplication by $2^{-\ell}$ permutes residues modulo $63$. At that level $J$ gives one copy of each of the $63$ equally spaced shifts and an extra copy of zero. Shifts at different levels need not be independent. 
\par
Let $C_j$ denote the opening and delay payments of leaders mapped to $j$, in original units. For each selected $j$ again normalize $W_j=1$ and write $q=w_j$, $b=s_j$, $\delta=b-t_j$. Now $1/2<q\le1$. The selected client need not be a leader. We bound $C_j/W_j$ for each realization of the calendar. By nesting, no home in the group straddles $b$ or $b+1$.

Before $b$ the disjoint homes cost at most $4(q+\delta)$ since each leader pays at most four times its width. In $[b,b+1)$ the same argument gives four. If $\delta\ge1/2$, every leader of width less than one has $w_i\le1/2$, so $t_i<t_j+1/2\le b$. Its home ends by $b+1/2$. Such homes together cost at most two. Alternatively a single width-one leader costs at most $2q+2$, which bounds the cell in either case.

For every shift, a leader of width less than one completes before $b+1/2$ and its home ends by $b+1$. Only a width-one leader can occupy the next cell. This requires $t_i\ge b$, hence $\delta<q$ since $t_i<t_j+w_i\le t_j+q$. No later cell is used. Combining the three bounds gives
\begin{align*}
 C_j/W_j&\le 6q+2+g(\delta),\\
 g(x)&=4x+2(1-q)\mathbf 1_{\{x<1/2\}}\\
 &\qquad +(2+2q)\mathbf 1_{\{x<q\}}.
\end{align*}

Appendix~\ref{app:calendar} averages this piecewise linear function over the 63 distinct shifts and the duplicated tick, then over the 32 scales. It gives $\E[C_j]\le95w_j/6$. Summing over fixed groups bounds expected opening and delay by $95G/6$.

\begin{proof}[Proof of Theorem~\ref{thm:facility}]
The connection cost is at most $17.5\sum_i p_i$ for every calendar.
Adding the two respective time bounds and using Lemma~\ref{lem:growth}
proves both ratios, including when $\OPT=0$. All homes end in finite time.

For the bit bound, each client crosses each membership threshold
$d(x_i,f)$ and witness threshold $d(x_i,f)/5$ at most once, and each
opening age $c_f$ occurs once per client. Check these events together
with arrivals, freezing all eligible clients before computing new rates.
Exact rational LP optimization with successive coordinate tie breaking
takes polynomial time. Each rate has polynomial bit length by the
determinant bound for the packing matrix with bound constraints.
Start with a common denominator for input data and thresholds. In each
event step, dividing a remaining price gap by a positive rate and
updating all prices enlarges a common denominator by at most the product
of the nonzero rate numerators and denominators. Thus its bit length
grows polynomially. Prices grow by at most $\max_f c_f$, so the same
holds for numerator lengths. Positive ages give polynomial-bit rounded
widths and boundaries by rational comparison. The calendar schedules
only starts and ends of occupied homes and skips empty cells.
\end{proof}

Appendix~\ref{app:witness} gives a line instance on which serving each group at its leader's witness costs nearly $17.5\OPT$ in connections alone under either calendar. Choosing the cheapest site for the completed group avoids this loss on that instance.

\section{How much sharing preserves the lower bounds?}\label{sec:tariffs}

Root the tree temporarily at the site chosen by a batch. For edge $e$ let $m_e$ count the assigned paths through $e$. Keep the fee and maximum delay unchanged and charge
\[
 \sum_e w_e\phi(m_e)
\]
for connections. Assume $\phi$ is nondecreasing on the nonnegative integers, with $\phi(0)=0$, $\phi(1)=1$ and nonincreasing increments. The two previous rules have $\phi(m)=m$ and $\phi(m)=\mathbf 1_{\{m>0\}}$. Each edge still gives a submodular cost since its marginal price decreases with the number of paths.

A natural intermediate rule charges for at most $B\ge1$ paths on each edge. For a batch $A$ rooted at $f$, this has a second description,
\begin{equation}\label{eq:rent}
 \sum_e w_e\min\{m_e,B\}=
 \min_{S\ni f}\left(Bw(S)+\sum_{i\in A}\dist(x_i,S)\right),
\end{equation}
where $S$ ranges over connected subtrees. Any such purchase pays either $B$ or $m_e$ per unit length. Moving towards $f$ can only increase the path count, so the edges with $m_e\ge B$ together with $f$ form a feasible minimizing subtree. For the common batch in Figure~\ref{fig:path}, the three loads are $8,4,0$. At $B=5$ it is optimal to buy just the left edge and pay for four individual crossings of the middle edge.

\begin{theorem}\label{thm:tariff}
If $\lambda=\inf_{m\in\mathbb Z_{\ge1}}\phi(m)/m>0$, there is a strict deterministic ratio $33.5/\lambda$. If instead
\begin{equation}\label{eq:doubling}
 \inf_{b\in\mathbb Z_{\ge1}}\frac{\phi(2b)}{\phi(b)}=1,
\end{equation}
both lower bounds of Theorem~\ref{thm:main} carry over, even with an additive constant fixed for each tree. For every fixed bounded $\phi$, both orders are tight in $k$.
\end{theorem}

\begin{proof}
Since $\lambda m\le\phi(m)\le m$, any schedule costs at most its individual price and at least $\lambda$ times that price, including fees and waiting. Apply Theorem~\ref{thm:facility}. Zero-length edges may first be contracted, retaining site labels. Similarly if $\sup_m\phi(m)=C<\infty$, the shared price bounds the actual price from below and $C$ times the shared price bounds it from above. The two tree algorithms therefore lose at most a factor $C$. Monotonicity and boundedness imply \eqref{eq:doubling}.

We prove the uniform lower bounds. An online policy could split copies of one request over many purchases to keep every edge below a cap. The projection below accounts for all such splits without asking the policy to identify an original request in advance.

Fix either family in Section~\ref{sec:lb}, including any padding. All request sites have distance at least one to every root. Write $W$ for the whole tree length and $n\ge1$ for a uniform bound on the number of occurrences over all possible inputs of a given height and repetition count. Fix $0<\epsilon<1$. Choose an integer $S\ge nW/\epsilon$ and then an integer $b$ such that
\[
 \phi(nSb)\le (1+\epsilon)\phi(b).
\]
Indeed, for each integer $L\ge2$, decreasing increments give
$\phi(Lb)-\phi(b)\le(L-1)(\phi(2b)-\phi(b))$. Apply \eqref{eq:doubling} with $L=nS$.

Multiply every edge length by a fixed integer $p\ge1/\epsilon$. Let $c=p\phi(b)$ and multiply dates by $d=\lceil c\rceil\le(1+\epsilon)c$. Replace each original occurrence by $Sb$ identical, separately labeled copies. Keeping all copies together in the original offline batches gives
\begin{equation}\label{eq:rep-off}
 \OPT_\phi\le(1+\epsilon)c\,\OPT_{\rm sh}
\end{equation}
since no edge carries more than $nSb$ paths. The lower-bound trees have zero fees.

Simulate the tariff policy online. For an unserved original, project it to the first action assigning at least $b$ of its copies. If all of its copies are exhausted in smaller actions, project it to the action exhausting the last copy. At each action serve all newly projected originals together at the same root, dividing the action date by $d$. Skip empty projected actions and continue simulating all residual copies. This is causal, feasible and preserves completion. Each projected delay is at most the simulated delay divided by $c$.

Every edge used by an original of the first kind carries at least $b$ copies in that action. Its unscaled length is paid by the tariff divided by $c$, counting shared edges once. All extra edges for originals of the second kind cost at most $nW$ in total. If even one such original exists, take the numbers $m_1,m_2,\ldots<b$ of its copies assigned in successive nonempty portions. Every such portion traverses a path of unscaled length at least one. Consequently
\[
 \ALG_\phi\ge p\sum_\ell\phi(m_\ell)
 \ge p\frac{\phi(b)}b\sum_\ell m_\ell=Sc .
\]
Thus $nW\le\epsilon\ALG_\phi/c$. Allowing this extra fraction of the total cost avoids any disjointness assumption about the two kinds of paths. We have proved
\begin{equation}\label{eq:rep-on}
 \ALG_{\rm sh}\le (1+\epsilon)\ALG_\phi/c .
\end{equation}

The projection works for each tape and the replication is fixed before any releases. For the deterministic adversary, choose $n$ for the entire family of possible transcripts. For the randomized distribution the transformation is independent of the realized tape. A ratio $r$ with additive term $\beta$ would give a projected ratio at most $(1+\epsilon)^2r$ with additive term at most $(1+\epsilon)\beta/c$. The edge multiplier $p$ is fixed as the repetition count grows. Only the multiplicities and date multiplier need change, so the additive term is uniformly bounded. The proof of Section~\ref{sec:lb} applies at each repetition count even to a different projected policy. For each fixed $k$ and $\epsilon$, first let the repetition count grow on that fixed scaled tree to absorb the additive term. Then let $\epsilon$ decrease to zero. This removes the factor $(1+\epsilon)^2$ from the comparison of worst-case ratios over trees, preserving the randomized lower bound of Theorem~\ref{thm:main}.
\end{proof}

In particular, the lower bounds hold uniformly for every finite cap $B\ge1$ and for $\phi(m)=\log_2(1+m)$. For $\phi(m)=1+\lambda(m-1)$ on positive loads, any fixed $0<\lambda\le1$ gives a constant upper bound. For free roots this last upper bound improves to $1/\lambda$ by serving every client immediately at a nearest root.

\section{Related work}

\paragraph{Random tree metrics.}
\citet{frt} give distributions over dominating tree metrics with expected stretch $O(\log |X|)$. In Section~\ref{sec:metrics} we use their random permutation and radius with the centers restricted to the $k$ roots. The resulting map may identify distinct points, so a separate argument is needed to realize the resulting virtual services in the metric.

\paragraph{Parking permits and leases.}
In the parking permit problem, a request for a driving day must be covered on that day. A purchased permit remains usable throughout its term. \citet{permit} obtained tight orders in the number $K$ of permit types. \citet{ct} determined the deterministic ratio $K$ and bounded the randomized ratio by $\ln K+\ln\ln K+O(1)$ with a matching lower bound up to an additive constant. Their upper bound works directly with fractional coverage by permits of different start dates. Their lower bound combines ski-rental instances recursively. We use their sequence in \eqref{eq:permit} to quantify the loss from finite horizons and the costs of joining branches. At height $h$ the randomized construction uses $\exp(\Theta(h\ln h))$ roots. The resulting bound in $k$ leaves a constant-factor gap in the leading term of the randomized ratio.

\citet{radii} encode permit intervals by subtrees of a hierarchically separated tree for online sum-radii clustering. A cluster can accommodate later demands. \citet{group} allow several permit units to meet simultaneous demand and give network leasing applications. In our model a new arrival at the same vertex can require a fresh purchase. Proposition~\ref{prop:lease} quantifies the cost of choosing the entire subtree when a request arrives, even when the lease can cover future arrivals.

\citet{tcp} use a parking permit adversary for acknowledgment with general monotone batch penalties. In that construction the delay rule can encode different costs for different durations. Here the delay of a batch is always its oldest age with coefficient one. The choices arise from connecting different branches. A policy may clear part of the demand at one root, use another root for the rest, and leave the next round's spatial choices unrestricted.

\paragraph{Maximum delay.}
For one fixed root, \citet{single} give optimal deterministic and randomized guarantees of $2$ and $e/(e-1)$ on nondegenerate trees. \citet{cover} obtain constant bounds for realizable subadditive service costs. Taking the least single-root cost violates subadditivity, as the two-site example in the introduction shows. Replacing that cost by the cheapest forest permits several roots for a single delay payment. The charge in our model is per service even when two roots open simultaneously. In the mobile-server model of \citet{mobile}, each batch is served by a walk and the final location affects the next service. All our sites remain available in place.

\citet{stochastic} studies both multi-root aggregation and facility location under independent Poisson arrivals, with long-run ratios of expectations $e/(e-1)$ and $3$, respectively. These models already allow multiple sites and per-batch maximum delay. We compare against the optimum of each finite input, with no distributional assumption on arrivals. In particular, the common stopping time in Section~\ref{sec:lb} induces dependence across branches.

\paragraph{Individual delays and site choice.}
In classical online facility location, facilities persist and each client must be assigned upon arrival \citep{meyerson}. Prediction of this assignment is studied by \citet{jiang}. The temporary openings in Appendix~\ref{sec:predictions} additionally require a closing instruction. Our offline algorithm extends the primal--dual approach of \citet{jv} to intervals of eligible clients. 
 
\paragraph{Multi-root aggregation with additive delay.}
With a separate delay for each request \citep{mlap,azar,linear,nonmonotone}, splitting a batch at its service time preserves total waiting. Identifying the roots therefore gives a single-root Steiner problem on a graph. The framework of \citet{beyond} yields deterministic logarithmic upper bounds in the number of vertices for both this problem and facility location with delay.

On trees, the connected $0$-extension of \citet[Theorem~12]{englert} underlies the random terminal assignment in \citet[Theorem~6.7 and Lemma~6.8, version~1]{poissonadd}. Its expected spatial bound holds for each fixed input and therefore transfers randomized single-root guarantees even without Poisson arrivals. Theorem~\ref{thm:rootprojection} fixes one deterministic assignment for all inputs. Its root classes may be disconnected. We adapt the preceding-layer grouping used by \citet[Section~6.2, full version]{filtser} to steps whose lengths depend on distance to the roots. Appendix~\ref{app:additive} also shows how his fixed-scale partitions yield a qualitative constant.

A related spatial objective occurs in distributed multi-depot routing \citep{hwang}. There a partition assigns locations to depots before the request set is known. On a tree a shortest closed depot tour costs twice the length of its connecting subtree, by crossing each required edge in both directions. Thus Theorem~\ref{thm:rootprojection} also bounds the sum of tour lengths after applying the projection to each tour of an optimal assignment and combining tours at the same depot. Our online application uses the fact that additive waiting is unchanged by splitting at a fixed time.

\section{Discussion and future work}

The two algorithms pay for nearby requests in different ways. At a facility, a client contributes only the part of its price that exceeds its distance to that site. On a tree, many clients can use the same edge for a single payment. A tight subtree in the cover records that payment even if later arrivals make a larger batch preferable.

\paragraph{The cost of general metrics.}
The rooted Steiner forest bounds leave two gaps. Can the deterministic ratio be reduced from $k+2$ to $O(1+\log k)$? Can the randomized algorithm attain the tree order without the harmonic loss in the spatial projection? The interval construction loses only a constant. The harmonic term comes from the first scale at which two points choose different centers. A proof that charges only the separations that affect the service decision could avoid paying for every projected edge.

\paragraph{Fractional powers.}
For free roots, let an edge of length $w$ carrying $m>0$ paths in a batch cost $w m^\gamma$, with unused edges free. At $\gamma=0$ we obtain shared edges, and at $\gamma=1$ we obtain individual distances on the same tree. For $0<\gamma<1$ the charge per path tends to zero as the load grows, yet doubling the load always multiplies the cost by $2^\gamma>1$. Thus neither hypothesis of Theorem~\ref{thm:tariff} applies. Does every fixed $\gamma\in(0,1)$ admit a deterministic ratio independent of $k$? Even the case $\gamma=1/2$ is open. If the ratio grows for some exponents, how much can randomization save?

\paragraph{Predicted groups.}
When predicted assignments and closing times are available, requiring an optimal schedule on perfect advice changes the shared-tree ratio to $\Theta(k)$ (Appendix~\ref{sec:predictions}). Allowing a factor $1+\eta$ on perfect advice gives the lower bound in Corollary~\ref{cor:approx}. The prediction-free lower bounds still apply since the predictor can issue fixed uninformative instructions. Can a policy attain the larger of the two lower bounds up to a constant factor?

\section*{AI methodology}
We used artificial intelligence (aka AI) tools, specifically OpenAI's ChatGPT and Codex, for literature searches, algorithm and proof development, adversarial checks of candidate arguments, small-instance and arithmetic checks, and manuscript preparation. This included exploring the connection to parking permits, deriving the finite-height estimates, testing the lease comparison and developing the metric projection, interval construction and deterministic root assignment for additive delay.

\FloatBarrier

\FloatBarrier
\appendix
\section{Averaging the finite calendar}\label{app:calendar}
We calculate the expected cost of one selected group under the nested calendar. The virtual process and the priority scan of all clients depend only on the fixed input. We may therefore fix $j$ without conditioning on any leader event. The function $g$ bounds the variable part of $C_j/W_j$ in units of $W_j$.
The integral of $g$ over the unit interval is $I=3+q+2q^2$. Given $K$, measure time in these units. The first boundary strictly after $t_j$ puts a zero residue at lag one. Thus the 63 distinct lags are $(k+v)/63$ for $0\le k<63$, $0<v\le1$. Counting the ticks strictly below each threshold, their sum of $g$ minus $63I$ is at most
\[\begin{gathered}
 4v-2+(1-q)(1-2\mathbf 1_{\{v\ge1/2\}})\\
 {}+(2+2q)(1-v)\le2 .
\end{gathered}\]
For the first bound, a threshold $a$ cuts off at most $63a+1-v$ ticks. At $a=1/2$ the count is exactly $32$ for $v<1/2$ and $31$ otherwise. The term $4v-2$ is the discrepancy of the linear part $4x$. For $v<1/2$ the displayed bound simplifies to $1+q+2v(1-q)\le2$, and at $v\ge1/2$ it decreases by $2(1-q)$ relative to that expression. Taking the supremum on each of $(0,1/2)$, $[1/2,q)$ and $[q,1]$ shows that the extra tick contributes at most $\max\{6,6q+2\}$. Since $2+\max\{6,6q+2\}-I\le4$, restoring units gives
\[
 \E[C_j\mid K]/w_j\le7+(5+1/16)/q+2q.
\]
The right side decreases with $q$. Normalize $1\le w_j<2$ by a power of two. Take the largest $i\le31$ with $\rho^i\le w_j$. Since $47^{32}<2\cdot46^{32}$, for $K=k$ we have $q\ge\rho^{i-k}/2$ if $k\le i$ and $q\ge\rho^{i-k}$ otherwise. Increasing $i$ by one replaces the lower bound $\rho^{i-31}$ by the smaller $\rho^{i+1}/2$ in this multiset. The worst average occurs at $i=31$, yielding
\[
 \frac{\E[C_j]}{w_j}\le7+
 \frac{\sum_{k=0}^{31}((81/8)\rho^{-k}+\rho^k)}{32}
 <\frac{95}{6}.
\]
For an exact check, the two sums of powers are $(1-\rho^{-32})/(1-\rho^{-1})$ and $(\rho^{32}-1)/(\rho-1)$. Substitution bounds the last expression by $15.822$. Summing over the fixed groups bounds expected opening and delay by $15.822G\le95G/6$.

\section{The cost of committing to a facility witness}\label{app:witness}
The connection estimate of Lemma~\ref{lem:facility-service} is tight for both calendar policies. The same
line instance works for every draw of the randomized calendar.

\begin{proposition}\label{prop:facility-witness}
Each policy in Theorem~\ref{thm:facility} has competitive ratio at least
$17.5$ on finite subsets of the line, even allowing an additive constant
depending on the metric and opening costs.
\end{proposition}
\begin{proof}
Fix $\tau=2^{-m}$ for an integer $m\ge2$, set $\sigma=999\tau/1000$,
and put $R=9/4-2\tau$ and $D=4+R$. Use four facilities
\[
\begin{array}{c|cccc}
 \text{coordinate}&-5&-1&D+R&D+5R\\
 \hline
 \text{opening cost}&\sigma&1&1&\tau
\end{array}
\]
and two additional client locations $D$ and $0$. Release one client at
$D$ at time zero and $M$ clients at $0$ at time $\tau-\sigma$.

The first price starts at $R$ and grows at rate at most one.
Since $5(R+\tau)<D+5$, the site at $-5$ is out of reach through time
$\tau$. The first client therefore freezes at $\tau$ with witness
$D+5R$. Each client at zero starts with price one and freezes at the
same time with witness $-5$. The facility at $D+5R$ is too far from zero since $D+5R>5(1+\sigma)$. The two ages round to the same width.
This holds for $h=1/2$ on the deterministic grid. On every randomized
grid the largest width strictly below $\tau$ is at most
$\rho^{31}\tau/2<\sigma$. The common completion time now gives identical
homes for all clients. The first client has higher priority and is close
to every other client since $D=4+R$.

Thus every client at zero connects to $D+5R$. Offline, one opening
at $-1$ serves these $M$ clients immediately, and a separate opening at
$D+5R$ serves the first client on arrival. Hence
\[\begin{gathered}
 \ALG\ge M(D+5R)=M(17.5-12\tau),\\
 \OPT\le M+1+\tau+5R .
\end{gathered}
\]
First choose $m$ large enough to exceed any proposed factor below
$17.5$, then increase $M$ on this fixed metric to absorb the additive
constant.
\end{proof}

One refinement is to keep the same calendar and open a site minimizing
$c_f+\sum_{i\in A}d(x_i,f)$ when the batch $A$ is complete. The leader's
witness remains feasible, so this change preserves both upper bounds.
On the displayed instance, choosing $-1$ already reduces the cost to
$M+O(1)$ for fixed $m$.

\section{Predicted sites and service times}\label{sec:predictions}

A prediction specifies where and when to serve. At each arrival epoch it assigns each new client to a site and may then close any open groups. A close serves all clients assigned to that site since its previous close. Map invalid names to a fixed site and ignore empty closes. The input and predictions are fixed independently of the algorithm's coins.

A prediction is complete if it closes every client and perfect if it also costs $\OPT$. Perfect predictions exist. Move optimal services to their last arrivals and merge same-site groups whose closed arrival spans intersect. Subadditivity and overlap ensure that cost cannot increase. The resulting spans at each site are disjoint, so the instructions can encode this schedule.

Exact consistency requires optimal cost on perfect predictions. Robustness bounds cost relative to $\OPT$ on arbitrary predictions, including incomplete ones. Both requirements are strict and use expected cost for randomized policies.

\begin{theorem}\label{thm:advice}
With exact consistency, individual connections admit robustness $42.5$ deterministically and $118/3$ in expectation. On shared trees with $k\ge2$ roots, a deterministic policy achieves robustness $2(k+1)+4(\lceil\log_2 k\rceil+2)$. Every exactly consistent policy has robustness at least $k+1$ in the worst case on a fixed such tree, even with randomization and complete predictions.
\end{theorem}

\subsection{What perfect advice can spend on a prefix}

After epoch $j$ let $O_j$ denote the offline optimum of the revealed prefix. Keep a schedule costing at most $U_j$, with $O_j\le U_j\le\alpha O_j$. Use the running maximum of the computed schedule costs to make $U_j$ nondecreasing, and keep the schedule for the current prefix. Restriction gives $O_{j-1}\le O_j$, so the running maximum preserves the bound. Use $\alpha=3$ by Theorem~\ref{thm:offline} for individual connections and $\alpha=2$ by \eqref{eq:surrogate} and Lemma~\ref{lem:cover} for shared connections. Initially $U_0=0$.

Write $S$ for completed predicted payments and $A$ for the sum of the oldest ages of all open groups. For individual connections let $D$ denote the sum of distances of pending clients to their predicted sites. For shared trees set $D=0$. We test
\begin{equation}\label{eq:test}
 S+D+A\le U_j .
\end{equation}
To justify the test, suppose a complete prediction costs $H$. Remove all revealed clients from the prediction at the current time. This saves every completed payment and every individual connection of a pending client. In an open group that retains future clients the earliest surviving arrival is no earlier than the current time, so its delay falls by at least its current oldest age. A group that disappears saves at least as much. Deleting a client from a shared tree may save no edges, explaining our choice of $D$. Combine the residual schedule with an optimal prefix schedule to obtain
\[
 S+D+A\le O_j+H-\OPT.
\]
In particular perfect advice always passes.

Process a proposed epoch tentatively before any service. If it fails, switch permanently to a fallback using the old accepted state and send the whole rejected wave to the fallback. In a gap the left side of \eqref{eq:test} grows at the number of open groups per time unit. Switch at equality when a group is open, processing arrivals first at a tie. This includes equality immediately after an accepted epoch. With perfect advice such equality strictly before the next epoch would contradict the bound an instant later. With incomplete advice a pending group eventually triggers a switch. At the switch the old state satisfies $S+D+A\le U$ with $U$ the last accepted prefix bound, also at a left limit.

\subsection{How to clear the old groups}

\paragraph{Shared connections.}
Restrict the old certificate schedule to the pending clients and merge subtrees using the same root. The total spatial cost is at most $U$. Execute these purchases at the switch. Each of at most $k$ new groups has oldest age at most $A$, so the total cost through clearance is
\[
 S+U+kA\le (k+1)U.
\]
Run the deterministic tree algorithm on the new and future clients. The optimum on this subsequence is at most the original optimum. Since $U\le2\OPT$, this proves the tree upper bound.

\paragraph{Individual connections.}
Obtain a static assignment of the old pending clients of cost $C\le U$ by restricting their certificate and retaining one opening per used site. For each pending group predicted at $f$, move the entire group to the used site $b$ nearest to $f$. If $b_i$ is the certificate assignment of $i$ in this group, then
\[
 d(x_i,b)\le d(x_i,f)+d(f,b_i)\le2d(x_i,f)+d(x_i,b_i).
\]
Merging at the destinations charges each old group at most one delay. Thus completed payments and clearance cost at most $S+C+2D+A\le3U$. Applying Theorem~\ref{thm:facility} to the new and future clients gives $33.5+9=42.5$.

For randomized recovery, reset the arrival dates of all old pending clients to the switch time. Run the randomized policy of Theorem~\ref{thm:facility} virtually on these clients and all new and future clients. The switch depends only on the input and advice, so the reset stream is independent of the calendar. Restricting an optimal schedule to this stream and moving earlier purchases to the switch time shows that its optimum is at most $\OPT$.

Independently of the virtual schedule, choose one representative $r_G$ per old group $G$. Interpret $\lceil\log_2|G|\rceil+12$ independent fair bits as a binary integer and reduce it modulo $|G|$. Each client has probability at most $(1+\varepsilon)/|G|$ for $\varepsilon=2^{-12}$, since the residue counts differ by at most one. In each physical service keep the new clients of the virtual service, replace each old representative by its whole group and omit all other old clients. Skip empty services and continue the virtual simulation unchanged.

Condition on the virtual schedule. Let $b_i$ denote the virtual site serving $i$, $D_G=\sum_{i\in G}d(x_i,f_G)$ the distance to the predicted site, and $B_G=\sum_{i\in G}d(x_i,b_i)$. Routing through $f_G$ and $x_{r_G}$ gives
\[
 \E\left[\sum_{i\in G}d(x_i,b_{r_G})\ \middle|\ \text{virtual schedule}\right]
 \le D_G+(1+\varepsilon)(D_G+B_G).
\]
Indeed the last two legs are repeated $|G|$ times. No extra opening is needed. The increase in delay is at most the sum of the ages at the switch of the groups expanded in that service. Summing charges each group once.

By Lemmas~\ref{lem:growth} and~\ref{lem:facility-service}, $\sum_G B_G\le17.5\OPT$ for every calendar. Appendix~\ref{app:calendar} bounds expected virtual opening and delay by $15.822\OPT$. Since $\sum_G D_G=D\le U\le3\OPT$ and $S+2D+A\le2U$, the expected ratio is at most
\[
 17.5+15.822+6+(3+17.5)2^{-12}<118/3.
\]

\subsection{Why a shared group can be costly to split}

\begin{figure}[ht]
\centering
\begin{tikzpicture}[x=1cm,y=.78cm,font=\small]
\foreach \y/\i in {1.4/1,0/2,-1.4/k}{
 \draw[PaperInk,thick] (0,0) -- (4.7,\y) node[midway,above,sloped] {$D$};
 \foreach \x in {.16,.32,.48,.64,.8}{\fill[PaperInk] ({4.7*\x},{\x*\y}) circle(1.5pt);}
 \draw[PaperBlue,thick] (4.7,\y) -- (6.2,\y) node[midway,above] {$1$};
 \fill[PaperTeal] (4.7,\y) circle (3pt) node[below=3pt] {$u_{\i}$};
 \fill[PaperBlue] (6.1,\y-.1) rectangle (6.3,\y+.1);
 \node[right] at (6.35,\y) {$r_{\i}$};}
\fill[PaperInk] (0,0) circle(2.5pt) node[left]{hub};
\node at (5.55,-.65) {$\vdots$};
\end{tikzpicture}
\caption{The forecast groups all early clients at $r_1$. The long arms have vertices every half unit, shown schematically. A dense second wave pays for all the arms. A single new client at $r_1$ leaves the policy with the full cost of splitting the old group.}
\label{fig:arms}
\end{figure}
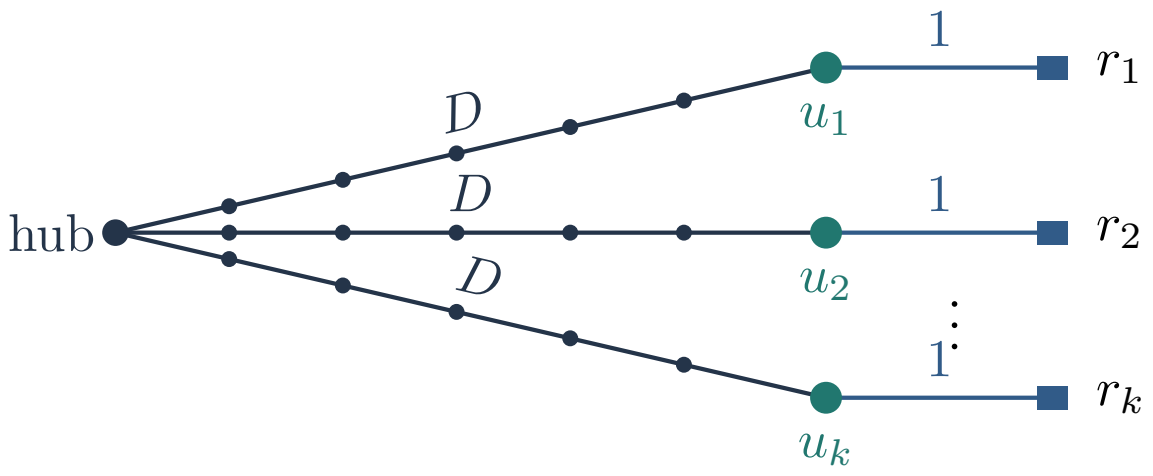

Use free roots. Take $k$ arms of integer length $D=k^2$ meeting at a hub. Subdivide each into edges of length $1/2$. Each tip $u_i$ is connected to a private root leaf $r_i$ by a unit edge (Figure~\ref{fig:arms}). The core consists of the arms and the hub. At time zero one client arrives at each tip. The prediction assigns all of them to $r_1$ without closing. Fix a rational $t=k-\delta$ with $0<\delta<1$.

On the dense continuation, at time $t$ release a client at every core vertex, including the tips. Assign all of them to $r_1$ and close. This costs $kD+1+t$. For any schedule let $q$ denote the number of services containing late clients. A service containing $n_j$ such clients must use a root edge and at least $n_j-1$ core edges. Summing over the $1+2kD$ late clients gives spatial cost at least
\[
 q+\frac{1+2kD-q}{2}=kD+1+\frac{q-1}{2}.
\]
If a late service includes an old client, the schedule pays delay at least $t$, and any old-only service adds at least one. If all old clients are served separately from the late clients, they cost at least $k$ in total. Indeed any batch with two old clients crosses two arms, and a singleton costs at least one. Since $t<k$, the forecast is optimal and every optimum leaves all old clients pending until $t$.

Now release just one new client at $r_1$ at time $t$, with the same site and close instruction. Its own service can be free, so $\OPT=k$. Exact consistency forces the policy to wait until $t$ on the dense continuation, almost surely even for a randomized policy since every feasible cost is at least the optimum. The histories agree strictly before $t$. On the sparse continuation, a batch serving two old clients costs at least $2D$, and otherwise the $k$ old clients each cost at least $1+t$. Since $2D=2k^2\ge k(1+t)$, the ratio is at least $1+t$ on this fixed input. Taking $\delta$ arbitrarily small on the same tree proves the lower bound on the worst-case ratio in Theorem~\ref{thm:advice}.

\begin{corollary}\label{cor:approx}
For $k\ge2$ and $0<\eta\le1/16$, even allowing expected cost $(1+\eta)\OPT$ on perfect predictions requires robustness $\Omega(\min\{k,1/\eta\})$ on shared trees.
\end{corollary}
\begin{proof}
Set $t=k/2$ and $D=\min\{k,\lfloor1/(8\eta)\rfloor\}\ge2$ in the same construction. A batch serving $m\ge2$ old tips traverses at least $m$ arms. Let $M$ count the old clients served strictly before $t$. These services cost at least $M$. If $M<k$, a remaining old client pays delay at least $t$ in its eventual batch. If $M=k$ the possible saving is only $t=k/2$. Consequently on the dense continuation the excess is at least $M/2$ in both cases. Hence
\[
 \E[M]\le2\eta(kD+1+k/2)\le k/4+(1+k/2)/8\le k/2 .
\]
Couple the two runs using the same random tape. Their histories agree strictly before $t$, so $M$ is the same in both runs. At least $k/2$ old clients therefore remain in expectation on the sparse continuation. A service of one pays delay at least $t$ and a service of $m\ge2$ pays at least $mD$. Dividing by $k$ proves robustness at least $\min\{t,D\}/2$.
\end{proof}

\section{Why additive delay permits root splitting}\label{app:additive}

Splitting a batch at its original service time preserves $\sum_{i\in A}(t-a_i)$. With maximum delay, splitting equally old requests among $q$ roots can multiply the waiting charge by $q$. Count vertices after representing fees by pendant edges and contracting zero-length edges.

\paragraph{General metrics.}
Identify the free roots with one vertex $o$. Simultaneous services project to their union at no greater cost. Conversely, expand metric edges into shortest paths and undo the identification. Each component serving a request reaches an original root. Use one root per component and serve requests mapped to $o$ at their own roots. Both maps work online and preserve the offline optimum. The lift is polynomial given the purchased network.

The quotient has at most $n$ vertices, and the one-root subclass is included. Thus with unrestricted computation the optimal strict ratios on metrics of at most $n$ vertices with at most $k$ free roots equal the one-root ratios, deterministically and against an oblivious adversary. For pairs $(x,o)$, \citet[Theorem~5.2, full version]{beyond} give a deterministic $O(1+\log n)$ upper bound. Unit-rate waiting meets their delay assumptions. Their Theorem~5.10 treats facility location separately.

\paragraph{Tree metrics.}
Identifying roots can create cycles. To preserve the tree, we assign vertices to roots in advance. Nearest-root assignment can be expensive. Attach $k$ vertices $x_i$ to a hub by edges of length $\varepsilon>0$, and attach a free root $r_i$ to each $x_i$ by a unit edge. Serving all $x_i$ from $r_1$ costs $1+k\varepsilon$ in space. Nearest-root assignment costs $k$.

Write $[u,v]$ for the path between two points of the geometric tree and $d_T$ for its length.

\begin{theorem}[Deterministic root assignment]\label{thm:rootprojection}
Let $T$ denote a finite tree with nonnegative edge lengths and a nonempty set $R$ of free roots. There is a deterministic map $f:V(T)\to R$ fixing every root such that, simultaneously for every connected subtree $S$ meeting $R$ and every $A\subseteq V(T)\cap S$,
\[
 \sum_{r\in R} w\left(\bigcup_{x\in A:\,f(x)=r}[x,r]\right)
 \le \frac{92}{9}\,w(S).
\]
The map is computable in polynomial time on rational inputs.
\end{theorem}

\begin{proof}
Contract zero-length edges. Choose a representative root in each class containing roots. Lift nonroot assignments to these representatives and fix every original root. The other roots in each class contribute only zero-length paths. We may therefore assume positive lengths and omit clients at roots.

\paragraph{Construction.}
Let $\delta(y)=d_T(y,R)$, measured in the full tree even for edge interiors. For preprocessing delete the roots and their incident edges. Orient each remaining component $C$ away from a fixed vertex $o$ of $C$. Mark $o$ as its first anchor. From an anchor $z$, mark the next anchor at distance $\delta(z)/4$ on each descending path that reaches this distance. Shared marks are a single anchor. Continue recursively. Each anchor has a unique preceding anchor on its path from $o$, called its parent. Take the parent of $o$ to be $o$.

For any point $y$ of $C$ let $b(y)$ denote the last anchor on $[o,y]$, including $y$ if marked. Group the vertices $x$ by the parent $z$ of $b(x)$, and assign every member of this group $G_z$ to one nearest root $r_z$ of $z$. Break ties by fixed orders throughout. Using the parent leaves a full step from $z$ to $b(x)$ whenever $z\ne o$. This step will pay for the connection to $r_z$. Figure~\ref{fig:anchors} illustrates the choice of the parent.

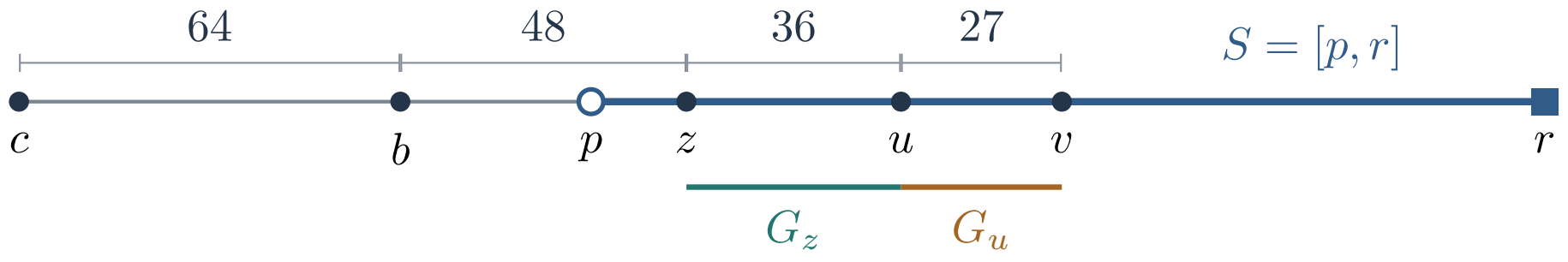
\begin{figure}[htbp]
\centering
\begin{tikzpicture}[x=.046cm,y=1cm,font=\small]
\draw[PaperInk!60,line width=.8pt] (0,0)--(256,0);
\draw[PaperBlue,line width=1.6pt] (96,0)--(256,0);
\foreach \x/\n in {0/c,64/b,112/z,148/u,175/v}{
 \fill[PaperInk] (\x,0) circle(2.2pt);
 \node[below=3pt] at (\x,0) {$\n$};}
\draw[fill=white,draw=PaperBlue,line width=1pt] (96,0) circle(2.7pt);
\node[below=3pt] at (96,0) {$p$};
\fill[PaperBlue] (256,0) ++(-3pt,-3pt) rectangle ++(6pt,6pt);
\node[below=3pt] at (256,0) {$r$};
\foreach \x/\xx/\n in {0/64/64,64/112/48,112/148/36,148/175/27}{
 \draw[PaperInk!55,{Bar[width=4pt]}-{Bar[width=4pt]}] (\x,.30)--(\xx,.30) node[midway,above=1pt,text=PaperInk] {$\n$};}
\draw[PaperTeal,very thick] (112,-.66)--(148,-.66) node[midway,below=1pt] {$G_z$};
\draw[PaperAmber,very thick] (148,-.66)--(175,-.66) node[midway,below=1pt] {$G_u$};
\node[above=3pt,PaperBlue] at (217,0) {$S=[p,r]$};
\end{tikzpicture}
\caption{A path of length $256$ oriented from $c=o$ toward its only root $r$. The last nonroot vertex is $v$. Consecutive anchor steps have lengths $64,48,36,27$. For clients $p,z,u,v$ in the blue subtree, the group anchors are $c,b,z,u$, respectively. The two colored segments pay for connections from $z$ and $u$. The anchors $c,b$ lie above $p$ and require a separate bound.}
\label{fig:anchors}
\end{figure}

\paragraph{Accounting in one component.}
Fix $S,A$. We may shrink $S$ to the hull of $A$ and one root it contains. For each component $C$ meeting $A$, let $W_C$ denote the total length of edges in $S$ internal to $C$ or joining $C$ directly to a root. These edge sets are disjoint, so $\sum_C W_C\le w(S)$. The intersection $S\cap C$ is connected. Its shallowest vertex $p$ is an ancestor of every client in $A\cap C$. Following $S$ from $p$ to its first root on a path to the chosen root gives $\delta(p)\le W_C$.

For each group meeting $A\cap C$, buy $U_z=\bigcup_{x\in A\cap G_z}[z,x]$ and separately buy the path $[z,r_z]$. These paths suffice since their union contains every required $[x,r_z]$. We bound costs separately by group, even if several groups use the same root.

\emph{Paths inside $S$.}
For a point $y\in[z,x]$ the last anchor $b(y)$ is either $z$ or a child of $z$. Thus the only possible group anchors whose paths contain $y$ are $b(y)$ and its parent. Integrating this multiplicity bound gives
\[
 \sum_z w(U_z\cap S)\le 2W_C.
\]

\emph{Anchors strictly below $p$.}
Each such $z$ lies on $[p,x]$ for a group member $x\in A$, so $U_z\subseteq S$. Choose one such $x$ per group. The segment $[z,b(x)]$ has length $\delta(z)/4$. Its interior has last anchor $z$, so the chosen segments have disjoint interiors across groups. The sum of the connection costs $\delta(z)$ for these anchors is at most $4W_C$.

\emph{Anchors at or above $p$.}
Let $b=b(p)$ and let $c$ denote its parent. For each $x\in A\cap C$ the path $[o,x]$ passes through $p$. Hence $b(x)$ is $b$ or a descendant of $b$. Its parent, if at or above $p$, must be $b$ or $c$. For either group, the paths from $p$ to its clients have already been counted. We need only pay $d_T(p,z)+\delta(z)$ once per group.

Since $d_T(p,b)\le\delta(b)/4$ and $\delta$ is $1$-Lipschitz, $\delta(b)\le4\delta(p)/3$ and $d_T(p,b)\le\delta(p)/3$. Applying the same bounds one step earlier gives $\delta(c)\le16\delta(p)/9$ and $d_T(p,c)\le7\delta(p)/9$. The remaining cost is at most
\[
 \left(\frac53+\frac{23}{9}\right)\delta(p)\le \frac{38}{9}W_C.
\]
If $b=c$ only one group is needed. The total is at most $(2+4+38/9)W_C=(92/9)W_C$. Summing over components proves the bound.

\paragraph{Bit complexity.}
After scaling by a common denominator, let $M$ denote the total integral length. If no edges remain there is nothing to mark beyond the component tops. On any remaining edge $uv$ of length $\ell$, the distance at coordinate $s$ from $u$ is
$\min\{\delta(u)+s,\delta(v)+\ell-s\}$, between $1$ and $M$. There are at most two affine pieces. Full steps within one piece multiply the distance by $5/4$ or $3/4$, giving $O(1+\log M)$ marks per edge including steps across a boundary. A traversal passes the last mark and remaining step length to every descending branch. Each step adds at most two fractional bits in the scaled coordinates. The marks have polynomial encoding length.
\end{proof}

\begin{corollary}\label{cor:additive}
For additive delay, let $D_{\le k}(n)$ and $R_{\le k}(n)$ denote the infimal strict deterministic and randomized competitive ratios on trees of at most $n$ vertices with at most $k$ free roots, respectively. Randomization is against an oblivious adversary. Write $D_1,R_1$ for the one-root case. For $n\ge2$ and $k\ge1$,
\[
 D_1(n)\le D_{\le k}(n)\le \tfrac{92}{9}D_1(n),\qquad
 R_1(n)\le R_{\le k}(n)\le \tfrac{92}{9}R_1(n).
\]
\end{corollary}
\begin{proof}
Run one copy of the single-root policy per root $r$ on the original tree, with substream $I_r$ assigned by $f$. Split each offline service by assigned root at its original time. Waiting is unchanged, so Theorem~\ref{thm:rootprojection} gives $\sum_r\OPT_r(I_r)\le(92/9)\OPT(I)$. Each $I_r$ is fixed independently of the coins. Summing a strict $\rho$ guarantee over copies therefore gives a strict $(92/9)\rho$ guarantee, also in expectation. Take infima. The one-root subclass gives the lower bounds.
\end{proof}

\paragraph{Relation to sparse partitions.}
A qualitative constant follows from \citet[Theorem~8, full version]{filtser}. At each dyadic scale $\Delta$, take a partition of diameter at most $\Delta$ in which every ball of radius $\Delta/4$ meets at most three parts. Restrict to vertices with $\Delta\le\delta(x)<2\Delta$. Send each nonempty part to a nearest root of one member, within $3\Delta$ of every member.

Take a closed walk using each edge of $S$ once in each direction. For each scale represented in $A$, the walk has length at least $2\Delta$ since $S$ meets a root. Divide it into equal pieces of length in $[\Delta/8,\Delta/4]$. On a piece meeting this scale, its first such client lies within $\Delta/4$ of every other such client, so the piece and at most three links of length at most $3\Delta$ connect them to their roots. This costs a constant times the piece length. Throughout a charged piece $\delta\in[3\Delta/4,9\Delta/4)$, so at most two scales charge any instant apart from endpoints.

\end{document}